\let\ManuscriptKernelLabel\label
\documentclass[
  aps,pre,reprint,superscriptaddress,
  amsmath,amssymb,floatfix,showkeys
]{revtex4-2}
\usepackage{graphicx}
\graphicspath{{figs/}}
\usepackage{microtype}
\let\label\ManuscriptKernelLabel
\makeatletter
\let\ltx@label\label
\makeatother
\usepackage[pdfversion=1.7]{hyperref}
\hypersetup{
  colorlinks=true,linkcolor=blue,citecolor=blue,urlcolor=blue,
  bookmarksnumbered=true,
  pdftitle={Forgetful trustors and mindful trustees: a path to trustworthiness on square lattices},
  pdfauthor={Haidong Zhang, Chaoqian Wang, Charo I. del Genio,
    Zhihai Rong, Stefano Boccaletti, Xin Lu}
}

\begin{document}
\title{Forgetful trustors and mindful trustees: a path to trustworthiness on square lattices}

\author{Haidong Zhang}
\email{zhanghaidong6227@outlook.com}
\affiliation{College of Systems Engineering, National University of Defense Technology, Changsha~410073, China}

\author{Chaoqian Wang}
\email[Corresponding author: ]{CqWang814921147@outlook.com}
\affiliation{School of Mathematics and Statistics, Nanjing University of Science and Technology, Nanjing~210094, China}

\author{Charo~I. del~Genio}
\email{the.paraw@gmail.com}
\affiliation{School of Mathematics, North University of China, Taiyuan~030051, China}
\affiliation{Institute of Interdisciplinary Intelligent Science, Ningbo University of Technology, Ningbo~315211, China}
\affiliation{Institute of Biophysics and Biomedical Engineering, Bulgarian Academy of Sciences, Ul. Academ. Georgi Bonchev 21, Sofia~1113, Bulgaria}

\author{Zhihai Rong}
\email{rongzhh@dhu.edu.cn}
\affiliation{School of Information and Intelligent Science, Donghua University, Shanghai~201620, China}

\author{Stefano Boccaletti}
\email{stefano.boccaletti@gmail.com}
\affiliation{School of Mathematics, North University of China, Taiyuan~030051, China}
\affiliation{Institute of Interdisciplinary Intelligent Science, Ningbo University of Technology, Ningbo~315211, China}
\affiliation{International Research Center of Complexity Sciences, Hangzhou International Innovation Institute, Beihang University, Hangzhou~311115, China}
\affiliation{CNR, Institute for Complex Systems, 50019 Florence, Italy}

\author{Xin Lu}
\email[Corresponding author: ]{xin.lu.lab@outlook.com}
\affiliation{College of Systems Engineering, National University of Defense Technology, Changsha~410073, China}

\date{\today}

\begin{abstract}
Maintaining trust and trustworthiness is fundamental for modern economies, where the decisions of individuals are shaped not only by their current performance but also by the historical records of their peers, and where trustors and trustees may differ in their evaluation of past interactions. Here, we propose and study a memory-based asymmetric trust game on square lattices. We find that longer trustor memory can impede the evolution of trust and trustworthiness, whereas longer trustee memory can promote it. We show that this is due to an inertia effect in strategy propagation, which is a direct consequence of memory. The memory of trustors slows down the classic two-step invasion of spatial trust games, a key mechanism of inter-role spatial reciprocity. Conversely, untrustworthy trustees spread rapidly through inert trustors. The memory of trustees, however, induces a suppression of this spread of untrustworthiness that outweighs the delay it causes in the two-step invasion, enhancing the overall advantage of inter-role reciprocity. Our model thus suggests that trust and trustworthiness in this spatial setting can benefit when trustors evaluate their strategies over a short time span and trustees do so over a long one.
\end{abstract}

\maketitle

\section{Introduction}\label{secintro}

Reciprocity is a ubiquitous phenomenon in nature, with many scholars seeking to explain how cooperative behaviors arise~\cite{axelrod1981evolution,pennisi2005did,rand2013human,qi25,Liu25,Zha26}. Evolutionary game theory, which integrates fundamental concepts in game theory and biology, provides a powerful theoretical framework for studying their emergence and persistence~\cite{smith1973logic,weibull1997evolutionary,lieberman2005evolutionary,nowak2006evolutionary,allen2017evolutionary,hilbe2023evolutionary}. To increase the realism of the results, one can formulate models whose dynamics take place on complex networks, rather than on a mean-field, all-to-all topology. Compared to well-mixed populations~\cite{chica2018evolutionary,da2019environmental}, network structures, including lattices, regular graphs, small-world networks and scale-free networks have a characteristic effect on the emergence of cooperation, which can also be affected by the presence of multiple layers in the network~\cite{nowak1992evolutionary,santos2005scale,fu2007evolutionary,zhong2007evolutionary,luo2016cooperation,wu2024general,wang2026public}. Such structures can support clusters of cooperators, although whether clustering favors cooperation depends on the game, topology, and update rule. Beyond pairwise interactions, higher-order network models describe collective interactions involving more than two individuals~\cite{battiston2025higher}.

To investigate specific social norms, different game models are most commonly employed. Thus, for example, the Prisoner's Dilemma and the Snowdrift games are frequently used to explore cooperation~\cite{doebeli2005models}, whereas the Ultimatum Game allows one to examine fairness~\cite{nowak2000fairness} and Coordination games to study coordination~\cite{cooper1999coordination}. Sender--receiver games examine the evolution of honesty and belief in well-mixed populations and on networks, with outcomes depending on payoffs and topology~\cite{capraro2019lying,capraro2020lying}. One more group of games, usually referred to as Trust games, focuses on trust and trustworthiness, which are considered cornerstones for the smooth functioning of modern society~\cite{berg1995trust}. These questions also extend to hybrid human---AI populations, where trust and cooperation are topics of investigation~\cite{han2026social}.

In the classic trust game, an asymmetric interaction occurs between a trustor and a trustee: the trustor invests part of an endowment to the trustee; the investment is then multiplied, and the trustee decides how much to return to the trustor~\cite{berg1995trust,lim2024truster,wang2025inter}. Under selfish preferences, the trustee's payoff-maximizing strategy is to keep the entire investment, producing a social dilemma that contrasts with the widespread occurrence of trust in real-world scenarios~\cite{cohen2021trust}. Evolutionary trust models have examined buyer--seller coevolution~\cite{masuda2012coevolution} and the effects of strategy-updating rules in structured populations~\cite{wang2024evolution}. Imitation within subpopulations sharing the same payoff matrix provides a related framework for heterogeneous populations~\cite{masuda2014evolution}. History-dependent behavior has also been examined in repeated trust-game experiments~\cite{englewarnick2004evolution} and in models of community enforcement with bounded historical records~\cite{bhaskar2019community}. Population structure provides another perspective on fairness and trust~\cite{tarnita2015fairness}. The effects of role-specific averaging of individuals' own payoff histories on strategy imitation in spatial trust games remain less clear.

To model such memory effects, two main forms have usually been used in evolutionary game theory. The first, sometimes called action-history memory, focuses on the actions of the specific partners in previous interactions, and is most commonly studied in the context of repeated games. Classic strategy examples include ``tit-for-tat'', under which one behaves depending on whether a partner cooperated in the previous round, and ``win-stay, lose-shift'', under which one continues the current behaviour following a favorable outcome and switches otherwise~\cite{nowak1993strategy,press2012iterated,el2015behavior,wang2026survival}. The second form, payoff memory, does not track the actions of the partners, but rather records an individual's own accumulated payoffs over a number of recent rounds, with the time-averaged payoff driving strategy imitation~\cite{challet1998minority,wang2006memory,qin2008effect,liu2010memory,horvath2012limited,wang2014memory,stewart2016small,dong2019memory,huang2024memory}. Here payoff memory denotes temporal averaging of an individual's realized payoffs. These payoffs depend on its own strategy and on local interactions, but the averaging rule does not identify past partners or encode their action histories. However, payoff memory has been studied mostly in symmetric games rather than role-asymmetric games such as the trust game, leaving the question open of determining the relative importance and different effects of memory in different roles.

In this article, we study role-specific payoff memory in a two-player trust game on checkerboard square lattices. Trustors and trustees use separate averaging windows when comparing their payoffs with those of same-role imitation targets. We examine how these windows affect investment, trustworthiness, and spatial strategy propagation. The analysis concerns this lattice construction and the parameter ranges tested; extensions to other games and interaction structures are discussed as open questions.

\section{Model}\label{sec_model}

We consider a memory-based spatial trust game in which trustors and trustees have in general different payoff-memory lengths used for strategy imitation.

\begin{figure*}[t]
    \centering
    \includegraphics[width=0.8\textwidth]{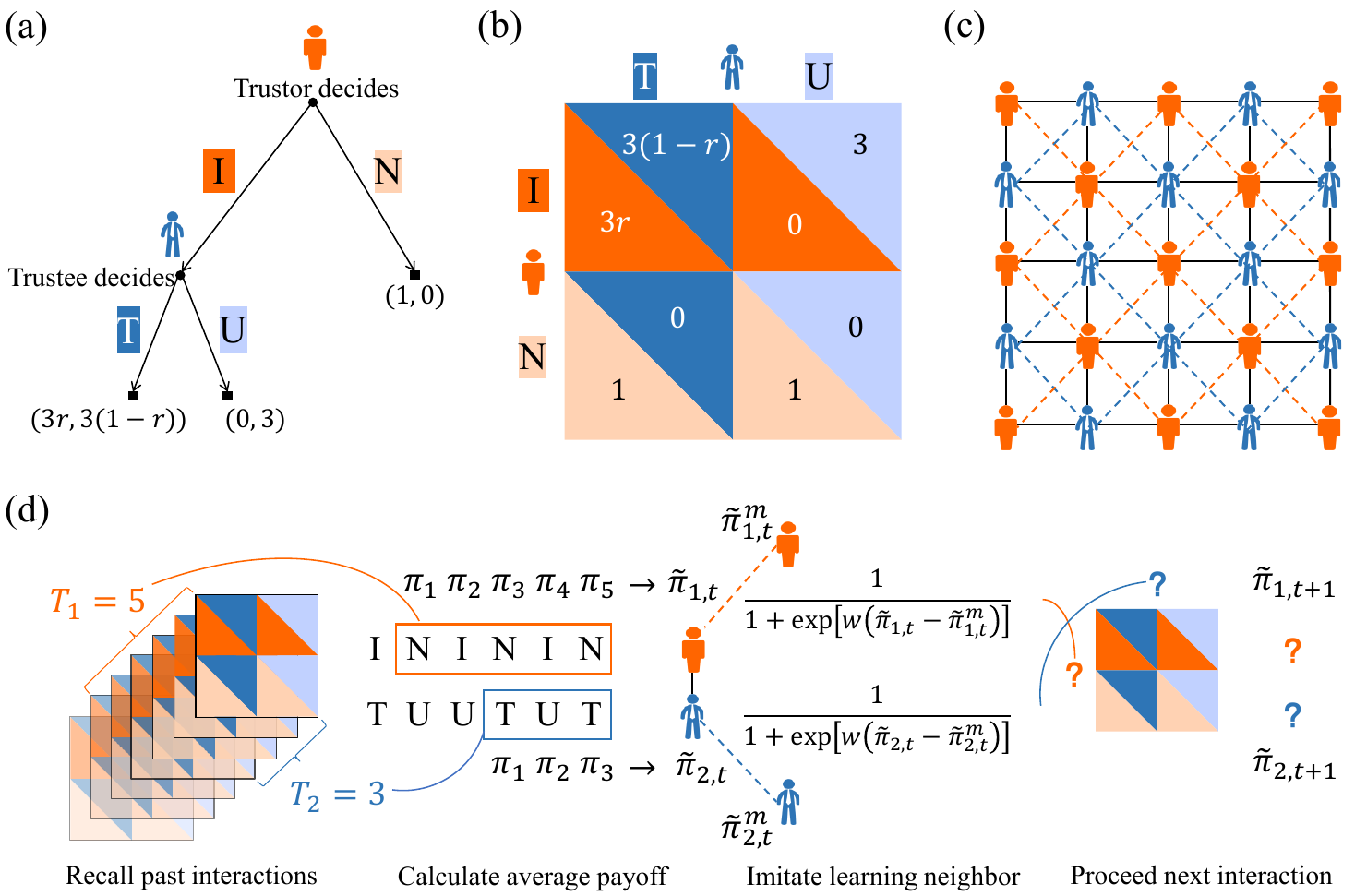}
    \caption{\textbf{Trust game with memory.} (a) The game tree form of the trust game, conducted in two stages. (b) The matrix form of the trust game, where the row player represents the trustor and the column player represents the trustee. (c) Lattice network structure separating game interactions and strategy learning. In each time step, black solid lines indicate game interactions, while orange (blue) dashed lines indicate imitation behaviors occurring between trustors (trustees). (d) A trustor--trustee pair decides its next interaction from memory-averaged payoffs in four stages: recalling past interactions, averaging their payoffs, imitating a same-role player according to these averages, and playing the next round with the updated strategies. Here $T_1$ and $T_2$ are the memory lengths of trustor and trustee, I~(N) denotes (not) investing, and T~(U) denotes (un)trustworthy behaviour.}
    \label{fig:model}
\end{figure*}

The underlying game is an asymmetric interaction between a trustor and a trustee, illustrated in Fig.~\ref{fig:model} in two complementary forms, namely the game tree and the matrix form. From the game-tree perspective, shown in Fig.~\ref{fig:model}(a), the game has two stages: in the first stage, the trustor decides whether to invest their endowment, normalized to 1~\cite{kumar2020evolution,wang2025inter}; in the second stage, the invested funds triple for the trustee, who then chooses whether to return a fraction to the trustor, with the return ratio denoted by~$r$, where $0<r<1$. Thus, if the trustor invests and the trustee returns, the trustor gains $3r$, while the trustee gains $3\left(1-r\right)$; conversely, if the trustor does not invest, the game ends (with the trustee's decision having no effect), leaving the trustor with the initial~1 and the trustee with~0. Note that we fix the investment-multiplication factor at~3 for comparability with the classic trust game and previous spatial trust game studies~\cite{berg1995trust,wang2025inter}.

From the matrix perspective, we classify the trustor's strategies as invest~(I) and not-invest~(N), and the trustee's strategies as trustworthy~(T) and untrustworthy~(U). The two roles are indexed by $\mathcal{N}=\{1,2\}$, with 1 denoting trustors and 2 denoting trustees. We represent the strategy of individual~$i$ as a vector $\mathbf{s}_i$. Specifically, if $i$ is a trustor (trustee), then $\mathbf{s}_i=(1,0)$ indicates strategy I~(T), and $\mathbf{s}_i=(0,1)$ indicates strategy N~(U). We indicate the payoff matrices for the trustor and the trustee in a single interaction as $\mathbf{M}_1$ and $\mathbf{M}_2$, respectively:
\begin{align}
&\mathbf{M}_1 = \begin{bmatrix}
3r & 0 \\
1 & 1
\end{bmatrix}\:, \\
&\mathbf{M}_2 = \begin{bmatrix}
3(1-r) & 0 \\
3 & 0
\end{bmatrix}\:.
\end{align}
By pairing corresponding elements from $\mathbf{M}_1$ and $\mathbf{M}_2^{\top}$, we construct the payoff matrix shown in Fig.~\ref{fig:model}(b). Note that in $\mathbf{M}_1$, the row player is the trustor and the column player is the trustee, whereas in $\mathbf{M}_2$ the roles are reversed.

The analysis of~$\mathbf{M}_1$ and~$\mathbf{M}_2$ shows that if $3r>1$ and the trustee is trustworthy, the trustor's investment strategy~I yields higher payoffs than non-investment~N, while the trustee can get a non-zero payoff. If $3r\leq1$, strategy~N weakly dominates~I in the one-shot game. For the trustee, since $3>3(1-r)$ always holds, strategy~U weakly dominates~T. Thus, for any $0<r<1$, a pure Nash equilibrium exists at $(N,U)$. This result, where no investment or trustworthiness occurs, contrasts with the widespread presence of trust in the real world~\cite{berg1995trust}.

To incorporate role-specific payoff memory into this asymmetric trust game, we define an individual's memory-averaged payoff as the arithmetic average of recent payoffs. We indicate with $k(i)$ the role of individual~$i$, so that $k(i)=1$ if $i$ is a trustor and $k(i)=2$ if $i$ is a trustee. The memory lengths $T_1$ and $T_2$ denote the numbers of previous time steps retained in addition to the current payoff for trustors and trustees, respectively. Thus, $T_1=0$ or $T_2=0$ corresponds to updating for trustors or trustees based only on the current payoff. When $T_1=T_2=0$, the model reduces to the synchronous update version of the classic spatial trust game. For individual~$i$ at time~$t$, its memory-averaged payoff $\tilde{\pi}_{i,t}$ is calculated as
\begin{equation}
    \tilde{\pi}_{i,t}
    =\begin{cases}
        \frac{\sum_{\tau=1}^t \pi_{i,\tau}}{t}
        & \quad\text{if $t\leqslant T_{k(i)}$} \\
        \frac{\sum_{\tau=t-T_{k(i)}}^t \pi_{i,\tau}}{T_{k(i)}+1}
        & \quad\text{if $t>T_{k(i)}$,}
    \end{cases}
\end{equation}
where~$\tau$ is the time index within the memory of the agents and~$\pi_{i,\tau}$ is the payoff of agent~$i$ at that time. When an individual changes strategy, it retains its own payoff history without resetting it or copying the imitation target's history.

The game takes place on an $L\times L$ lattice with periodic boundary conditions and even $L$, with individuals being assigned roles according to the parity of their row and column indices. Specifically, matching parities identify trustors and differing parities correspond to trustees. This setup ensures that the up, down, left, and right neighbors of agent~$i$, denoted as $\Omega_i^{+}$, have roles opposite to that of~$i$, while its diagonal neighbors, upper-left, lower-left, upper-right, and lower-right, denoted as $\Omega_i^{\times}$, share the same role as that of~$i$, as shown in Fig.~\ref{fig:model}(c). Game interactions only occur between neighbors of different roles, so that agent~$i$ only interacts with $\Omega_i^{+}$, while strategy imitation only takes place between neighbors of the same role, so that agent~$i$ only updates its strategy based on $\Omega_i^{\times}$. This bipartite assignment ensures that game interactions ($\Omega^{+}$) and strategy learning ($\Omega^{\times}$) occur on disjoint neighbor sets.

For payoff calculations, the immediate payoff~$\pi_i$ of agent~$i$ at a given time is defined as the average of the payoffs obtained from pairwise games in its interaction domain $\Omega_i^{+}$:
\begin{equation}
    \pi_i = \frac{1}{\left|\Omega_i^{+}\right|}\sum_{j\in\Omega_i^{+}}\mathbf{s}_i\cdot\mathbf{M}_{k(i)}\cdot\mathbf{s}_j^{\top}\:.
\end{equation}

\begin{figure*}[htbp]
    \centering
    \includegraphics[width=0.66\textwidth]{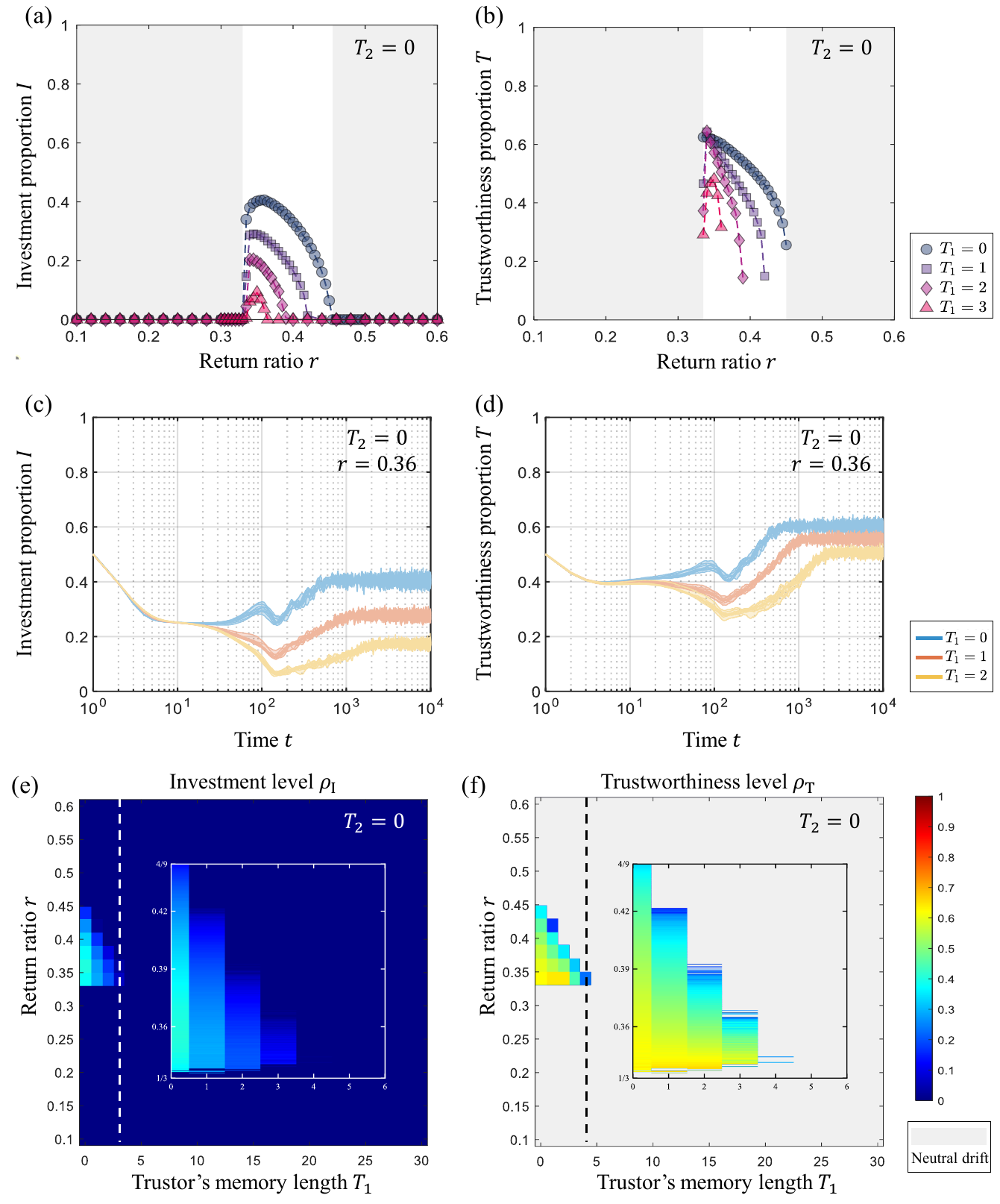}
    \caption{\textbf{The memory of trustors hinders the emergence of trust and trustworthiness.} (a)--(b) With $T_2=0$, the stationary proportions of the investment strategy~I (a) and the trustworthy strategy~T (b) generally decrease with $T_1$ within the return-ratio interval supporting their persistence; the nontrivial interval is sampled at $r=0.30,0.305,\ldots,0.50$. (c)--(d) At $r=0.36$, the time evolution of I (c) and T (d) shows lower late-time trust with longer trustor memory; shaded bands show the range over 10 independent runs. (e)--(f) Heatmaps of the stationary proportions of I (e) and T (f) in the $(T_1,r)$ plane, using $T_1=0,1,\ldots,30$ and $r=0.10,0.12,\ldots,0.60$: increasing $T_1$ shrinks the range of $r$ supporting trustworthiness and lowers its overall level; insets zoom into the nontrivial region. Gray regions indicate neutral drift between T and U in the absence of investment.}
    \label{fig:TrustorBad}
\end{figure*}

At time~$t$, each player~$f$ randomly selects an imitation target $m\in\Omega_f^{\times}$ from its learning neighbors and decides whether to copy its strategy according to the Fermi rule
\begin{equation}
    P_{f\leftarrow m}=\frac{1}{1+\exp\left[w\left(\tilde{\pi}_{f,t}-\tilde{\pi}_{m,t}\right)\right]}\:.
\end{equation}
Here, $P_{f\leftarrow m}$ is the probability that player~$f$ copies the strategy of the selected target~$m$, and~$w$ is the selection intensity, which is~10 unless otherwise specified. For large values of~$w$, each player is more sensitive to payoff differences between itself and its imitation target, making higher-payoff strategies more likely to be copied; conversely, when~$w$ is small, learning becomes more random. The imitation rule assumes that the focal player can access both the current strategy and the memory-averaged payoff of its selected same-role neighbor. Details of random sampling and implementation are provided in Sec.~\ref{sm_async} of the Supplemental Material~\cite{SM}.

\begin{figure*}[!htbp]
    \centering
    \includegraphics[width=0.87\textwidth]{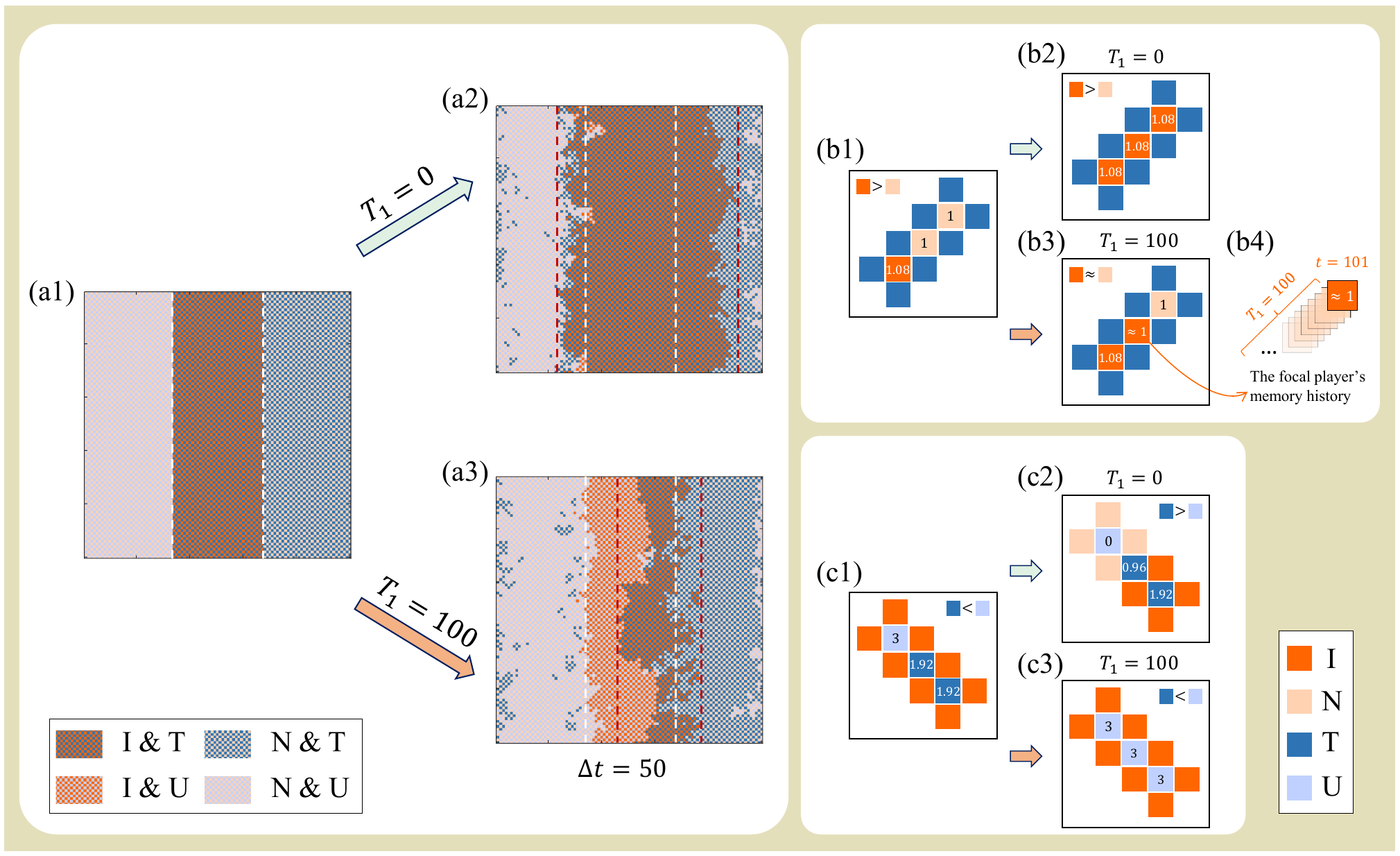}
    \caption{\textbf{Mesoscopic and microscopic mechanism for suppression of trust by trustor memory.} All panels use $r=0.36$ and $w=10$. (a1) Initial strategy distribution on an $L=50$ lattice: the left, middle and right thirds are N\&U, I\&T and N\&T, respectively. (a2) Snapshot after 50 rounds with $T_1=T_2=0$; red dashed lines mark the expansion boundaries of the I\&T region. (a3) Snapshot for $T_1=100$, $T_2=0$, after holding strategies fixed for 100 rounds and then allowing 50 rounds of updating; white dashed lines mark the initial boundaries. (b1)--(b2) In a T environment, I and N earn 1.08 and 1, respectively; conditional on selecting the I neighbor, N copies I with probability $1/\{1+\exp[10(1.00-1.08)]\}\simeq0.69$. (b3)--(b4) A newly converted I player retains 100 preceding N payoffs, giving an average of $(100+1.08)/101\simeq1.0008$ and reducing its propagation advantage. (c1)--(c2) U earns more than T in an I environment; the illustrated sequence includes neighboring I players adopting N and the focal trustee adopting T, earning 0.96 in a half-I/half-N environment. (c3) Earlier gains dilute recent losses in trustors' payoff averages, allowing I\&U configurations to persist temporarily. The depicted strategy changes are a possible realization of stochastic imitation.}
    \label{fig:ExTrustorBad}
\end{figure*}

Unless otherwise specified, simulations use an $L=600$ lattice, with strategies initially assigned independently at random with equal probability within each role and with empty payoff histories. In the main-text simulations, payoffs are calculated for all players at each time step, followed by synchronous strategy updates. The two asynchronous updating schemes examined in Sec.~\ref{sm_async} of the Supplemental Material preserve the opposite qualitative effects of trustor and trustee memory. The baseline dynamics uses imitation without mutation; additional tests of single-mutant invasion and continuous mutation are described in Sec.~\ref{sec:sm_q3_invasion} of the Supplemental Material.

We measure the fractions $\rho_{\mathrm I}$ of investing trustors and $\rho_{\mathrm T}$ of trustworthy trustees. Baseline runs end after 10000~rounds or earlier when either role becomes homogeneous, that is, when either fraction reaches 0 or 1. For runs reaching 10000~rounds, we average these fractions over rounds 5001--10000; for early-stopped runs, we record both fractions at the stopping step. Parameter grids and numbers of independent runs are specified alongside the corresponding results.

\section{Results}

Unless otherwise stated, each point in the parameter maps and stationary curves is obtained from one simulation run. We use stationary proportions for the numerical estimates obtained with the stopping and averaging protocol in Sec.~\ref{sec_model}; these estimates remain subject to finite-time relaxation, as examined in Sec.~\ref{sm_time} of the Supplemental Material.

\subsection{The memory of trustors inhibits trust}

\begin{figure*}[htbp]
    \centering
    \includegraphics[width=0.66\textwidth]{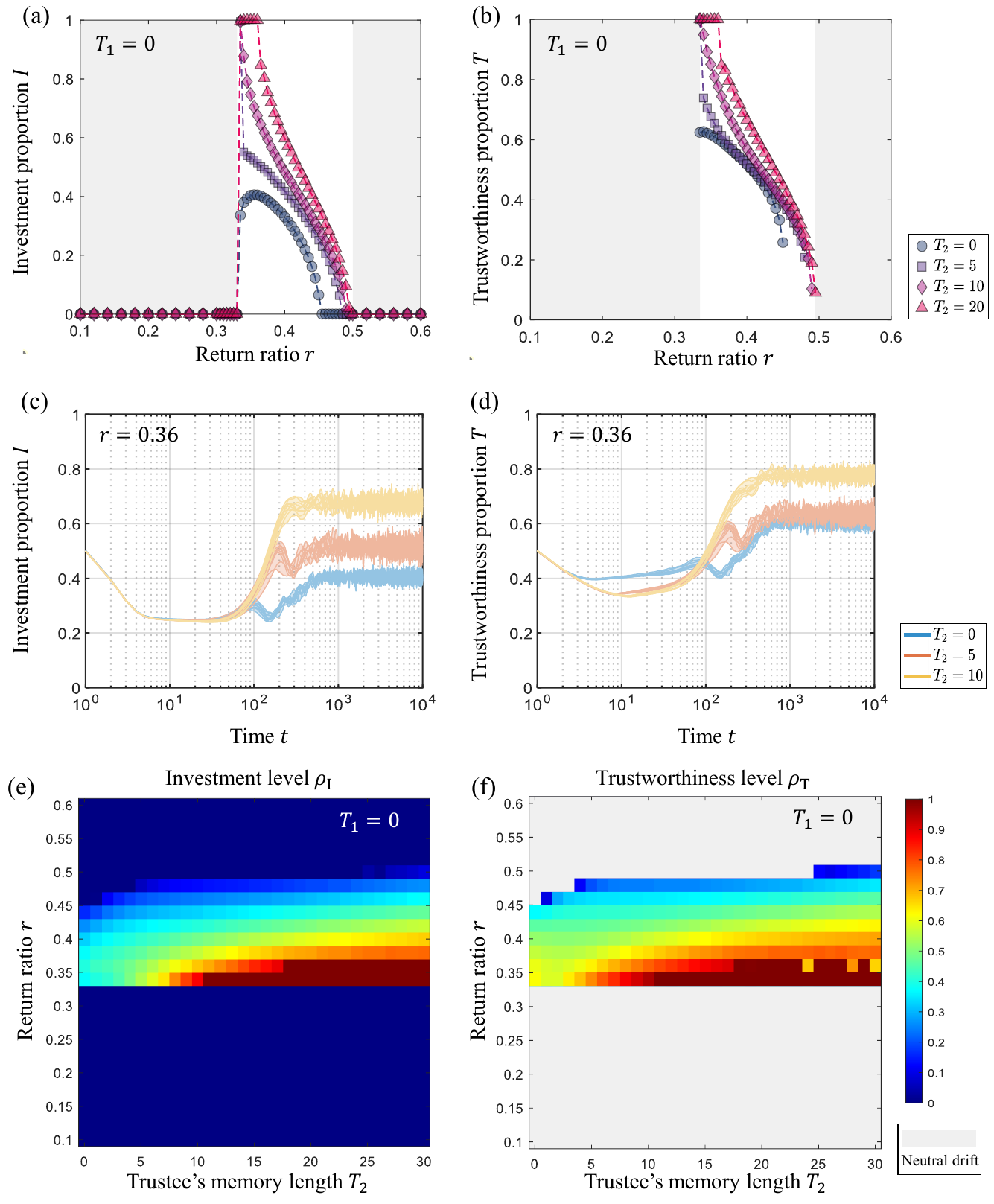}
    \caption{\textbf{The memory of trustees promotes trust and trustworthiness.} (a)--(b) With $T_1=0$, the stationary proportions of I (a) and T (b) generally increase with $T_2$ within the return-ratio interval supporting their persistence; the nontrivial interval is sampled at $r=0.30,0.305,\ldots,0.50$. (c)--(d) At $r=0.36$, the time evolution of I (c) and T (d) shows higher late-time trust with longer trustee memory; shaded bands show the range over 10 independent runs. (e)--(f) Heatmaps of the stationary proportions of I (e) and T (f) in the $(T_2,r)$ plane, using $T_2=0,1,\ldots,30$ and $r=0.10,0.12,\ldots,0.60$: the return-ratio intervals supporting trustworthy behaviour and complete adoption both widen with $T_2$. Gray regions indicate neutral drift between T and U in the absence of investment.}
    \label{fig:TrusteeGood}
\end{figure*}

To isolate the effect of trustor memory, we first fix the trustee memory length at $T_2=0$, and find that increasing the length of the trustor's memory hinders the emergence of trust. In fact, as the trustor's memory length grows from~0 to~3, the stationary proportions of investing trustors~I and of trustworthy trustees~T generally decline, as shown in Fig.~\ref{fig:TrustorBad}(a)--(b). Furthermore, across different memory lengths, the behaviours of trust and trustworthiness with varying return ratios are consistent with those observed in the classic spatial trust game~\cite{wang2025inter}, where a moderate return ratio best promotes trust and trustworthiness.

To examine how this suppressive effect develops, we track the proportions of I and T over the simulation time. The trajectories in Fig.~\ref{fig:TrustorBad}(c)--(d) remain close during the initial transient, then separate and approach late-time levels that decrease with $T_1$. The 10 independent runs at each setting remain tightly clustered, indicating small run-to-run fluctuations in these time-evolution results.

To probe this effect over a broader parameter range, we extend $T_1$ to 30 and generate heatmaps of the stationary proportions of I and T in the $(T_1,r)$ plane. Figure~\ref{fig:TrustorBad}(e)--(f) further shows that the trust-supporting region contracts as trustor memory increases. At $T_2=0$, $r=0.36$, and $w=10$, investment disappears near $T_1=4$; the size and duration checks in Secs.~\ref{sm_size}--\ref{sm_time} of the Supplemental Material further examine this result.

\begin{figure*}[!htbp]
    \centering
    \includegraphics[width=0.87\textwidth]{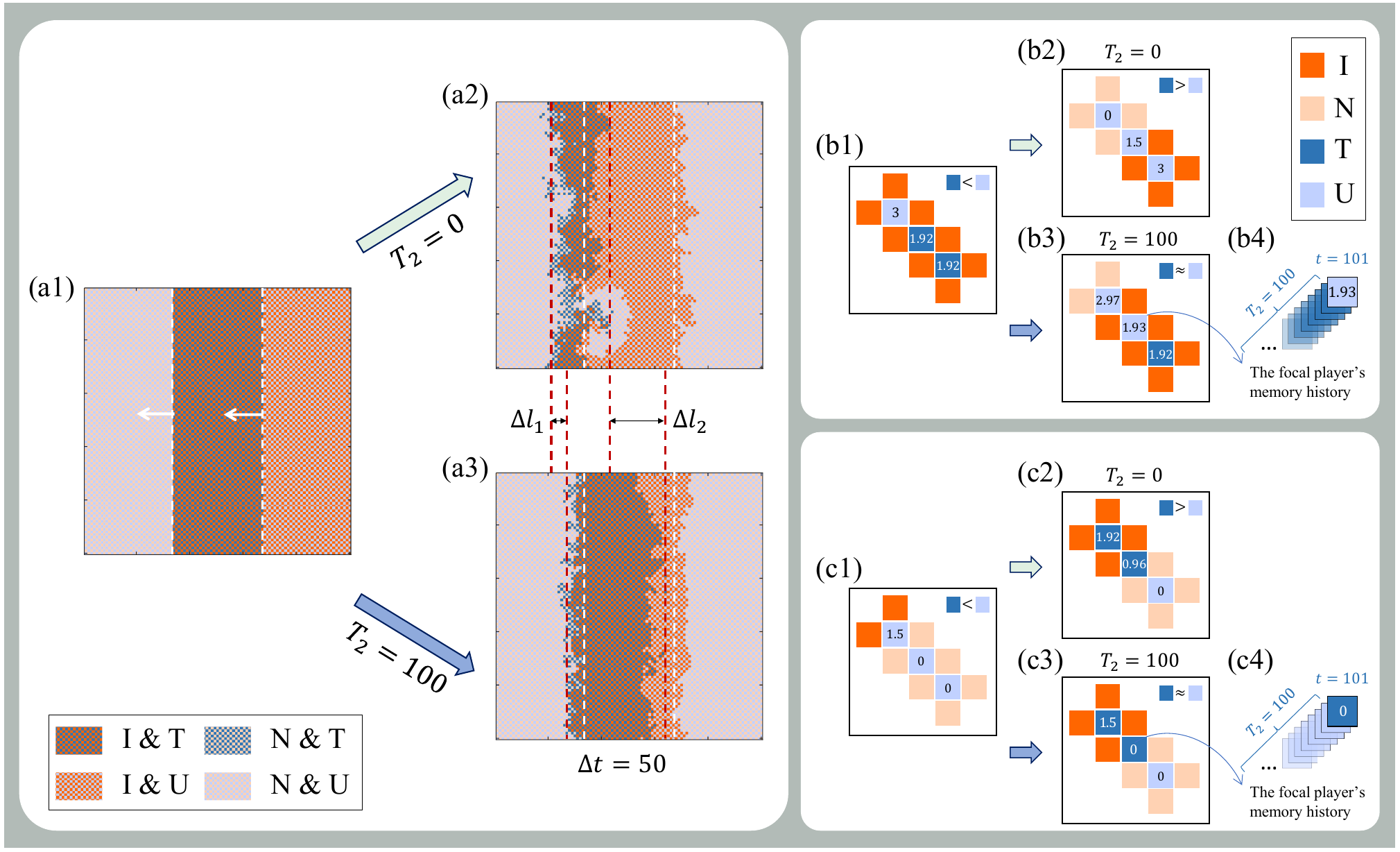}
    \caption{\textbf{Mesoscopic and microscopic mechanisms for promotion of trust by trustee memory.} All panels use $r=0.36$ and $w=10$. (a) Lattice snapshots ($L=50$) show the initial tripartite distribution N\&U, I\&T and N\&T, and compare evolution without memory with evolution at $T_1=0$, $T_2=100$. The long-memory example holds strategies fixed for 100 rounds before the 50 displayed rounds of evolution; dashed lines mark the boundaries and displacements $\Delta l_1,\Delta l_2$. (b1)--(b2) A possible sequence of T-to-U and I-to-N changes without memory. (b3)--(b4) A newly converted U player retains earlier T payoffs, reducing its averaged payoff advantage and slowing its propagation. (c1)--(c2) T acts as a pioneer entering a U region and creates favorable conditions for I to invade N. (c3)--(c4) Earlier U payoffs reduce the advantage of a newly converted T player, delaying T expansion. The depicted changes are a possible realization of stochastic imitation.}
    \label{fig:ExTrusteeGood}
\end{figure*}

To visualize the spatial mechanism underlying this suppression, we use the controlled initial configuration in Fig.~\ref{fig:ExTrustorBad}, holding strategies fixed for 100 rounds to fill the payoff histories in the long-memory example. Without memory, I in the initial I\&T region can expand rightward into N\&T and follow T leftward into N\&U. When trustor memory increases to $T_1=100$, this expansion is weakened; in the illustrated sequence, U enters the former I\&T region, forming temporary I\&U regions, after which withdrawal of investment further reduces the proportion of I. These snapshots illustrate how trustor memory weakens inter-role spatial reciprocity.

The microscopic payoff comparisons further explain this mechanism. When trustors are surrounded by trustworthy trustees, I earns 1.08 whereas N earns 1, giving I a propagation advantage. However, a player that has just switched from N to I and retains 100 preceding N payoffs has an average of only $(100+1.08)/101\simeq1.0008$ after adding its current I payoff. The smaller payoff difference reduces its advantage as an imitation target and slows the spread of I into N [Fig.~\ref{fig:ExTrustorBad}(b)]. The interface measurements in Sec.~\ref{sm_mechanism} of the Supplemental Material further show that increasing $T_1$ from 0 to 8 reduces the I-front speed in an all-T environment by 53.2\%.

On the other hand, earlier gains from I--T interactions dilute recent losses from I--U interactions, changing the local feedback between exploitation and withdrawal of investment [Fig.~\ref{fig:ExTrustorBad}(c)]. This allows I\&U configurations to persist temporarily in the illustrated sequence. Trustor memory therefore weakens the propagation advantage of I over N and changes the local dynamics following exposure to untrustworthy trustees, producing the suppressive effect on trust seen in the baseline scans.

\begin{figure*}[htbp]
    \centering
    \includegraphics[width=0.66\textwidth]{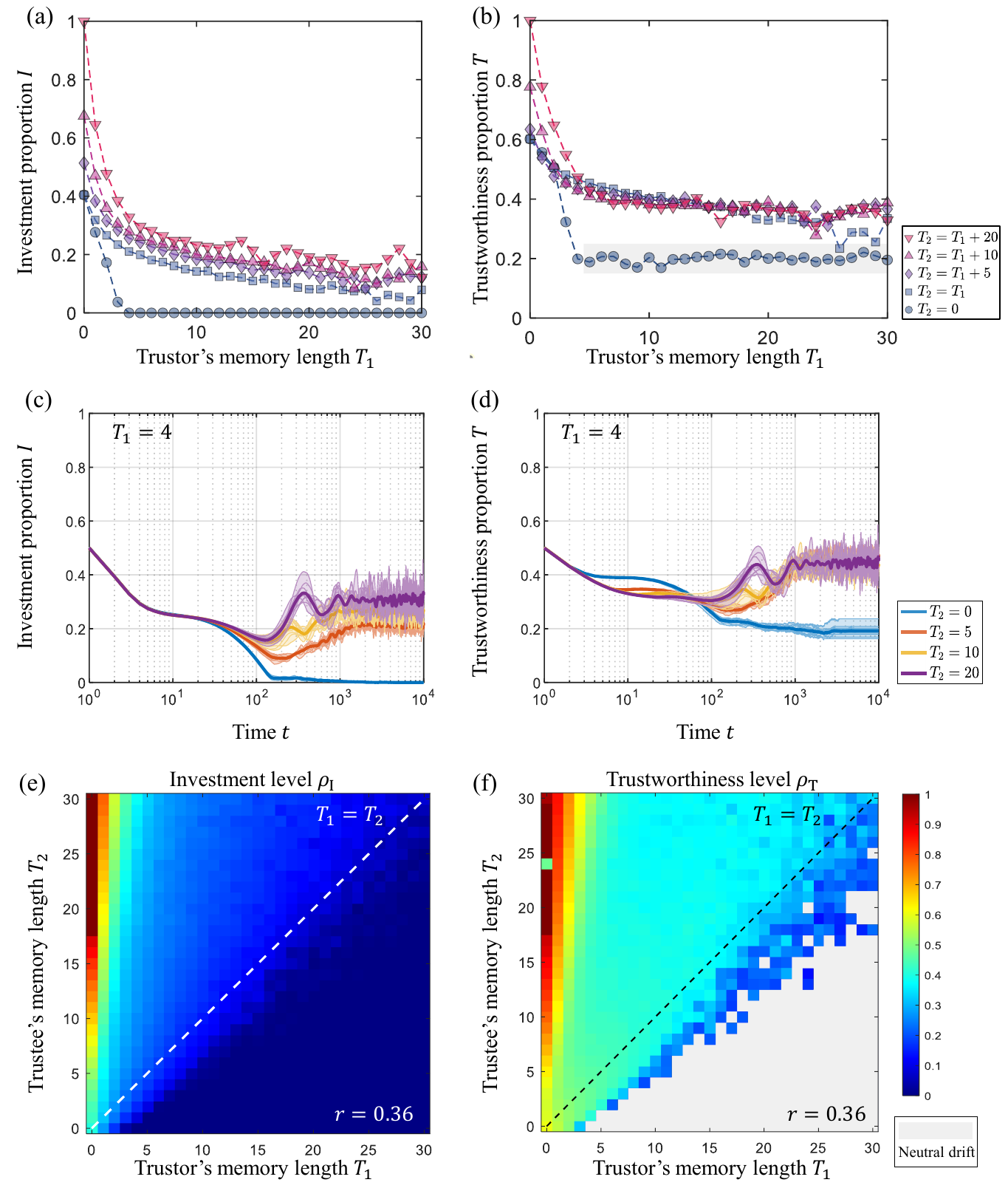}
    \caption{\textbf{Asymmetric effects of trustor and trustee memory.} (a)--(b) Stationary proportions $\rho_\text{I}$ and $\rho_\text{T}$ along different choices of trustee memory: investment declines with $T_1$ when $T_2=0$, while trustee memory can offset this suppression. (c)--(d) Time evolution at $T_1=4$: longer trustee memory raises investment and trustworthiness after the initial decline, with recovery on a timescale of $t\sim10^2$--$10^3$ rounds for the curves shown; shaded bands show the range over 10 independent runs. (e)--(f) Single-run maps on the grid $T_1,T_2=0,1,\ldots,30$, with elevated investment concentrated at shorter trustor memory and longer trustee memory. The gray region in (f) denotes investment-free states, where T and U undergo neutral drift once earlier nonzero payoffs leave memory. All panels use $r=0.36$ and $w=10$.}
    \label{fig:T1T2}
\end{figure*}

\subsection{The memory of trustees promotes trust}

Next, we examine the effect of the trustee memory length $T_2$ when trustors have no memory ($T_1=0$), finding that increasing $T_2$ promotes trust. As $T_2$ increases from 0 to 20, the stationary proportions of the investment strategy I and the trustworthy strategy T both increase, as shown in Fig.~\ref{fig:TrusteeGood}(a)--(b). As in the memoryless spatial trust game, moderate return ratios favor the emergence of trust and trustworthiness.

To examine how this promoting effect develops over time, we track the proportions of I and T in Fig.~\ref{fig:TrusteeGood}(c)--(d). The curves for different $T_2$ remain close at early times, then separate, with larger $T_2$ producing higher late-time investment and trustworthiness. Extending the memory length to 30, the heatmaps in Fig.~\ref{fig:TrusteeGood}(e)--(f) likewise show that trust and trustworthiness strengthen with trustee memory, while the return-ratio interval supporting complete adoption of I and T gradually widens.

Using the controlled setup of the preceding subsection, Fig.~\ref{fig:ExTrusteeGood}(a) illustrates the effect of trustee memory at the mesoscopic level. At an I\&T--N\&U boundary, T players adjacent to I earn more than U players adjacent to N, allowing T to enter the U region and create favorable conditions for I to follow. Meanwhile, U can spread into T in regions supported by investing trustors. Longer trustee memory reduces the payoff advantage of recently converted individuals and can therefore slow both propagation processes.

\begin{figure*}[htbp]
    \centering
    \includegraphics[width=\textwidth]{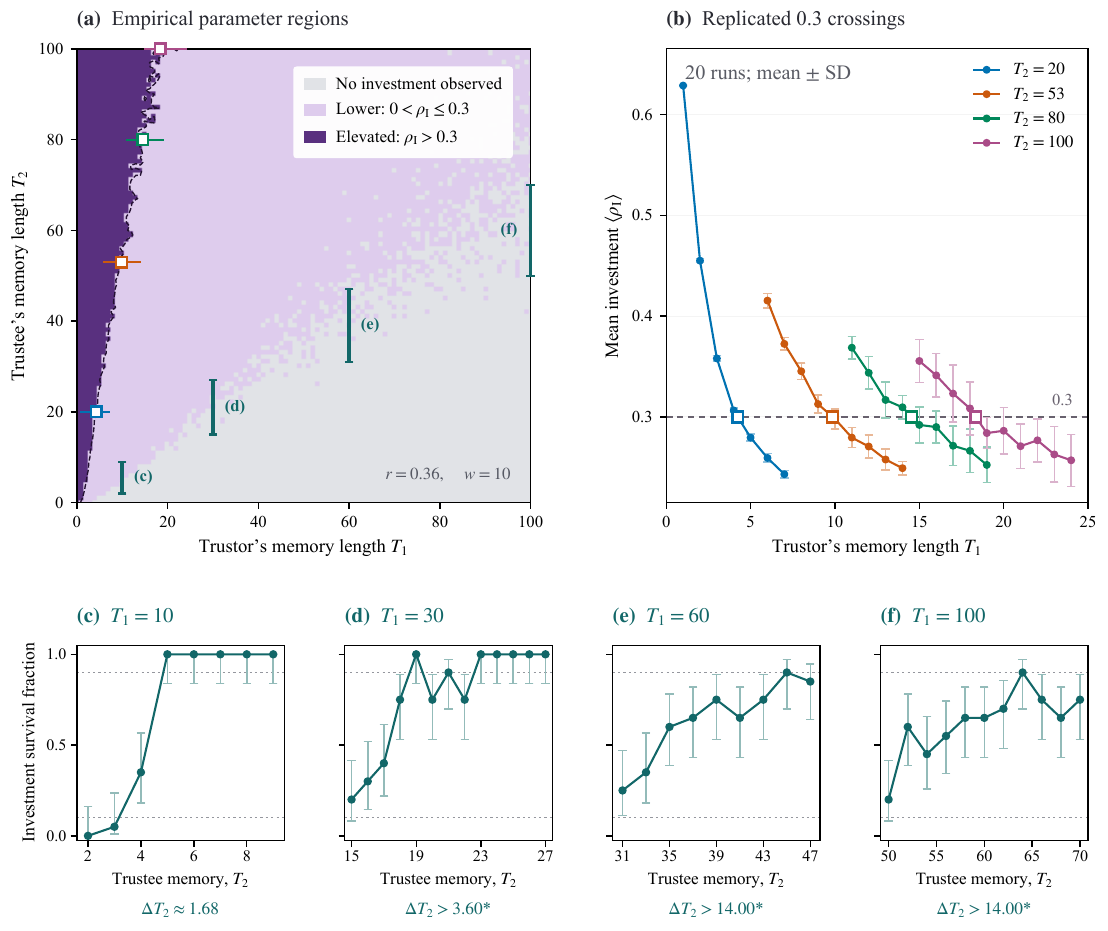}
    \caption{\textbf{Investment-level parameter regions of the game.}
(a) Single-run map for $T_1,T_2=0,1,\ldots,100$: gray, light purple, and dark purple indicate $\rho_\text{I}=0$, $0<\rho_\text{I}\leq0.3$, and $\rho_\text{I}>0.3$, respectively. The dashed contour marks the threshold $\rho_\text{I}=0.3$, used to distinguish different investment levels. Open squares mark replicated mean crossings; horizontal and teal vertical segments locate the sampled ranges in (b) and (c)--(f), respectively.
(b) Mean investment and one standard deviation from 20 independent runs per point.
(c)--(f) Investment survival fractions from 20 runs per point, with 95\% Wilson intervals. A run survives if at least one trustor still uses I at its recorded endpoint under the stopping protocol in Sec.~\ref{sec_model}. The survival fraction is the number of surviving runs divided by 20; dotted lines mark 10\% and 90\%. Reported spans use linearly interpolated first crossings; asterisks denote empirical lower bounds where the 10\% crossing is not bracketed. All panels use $L=600$, $r=0.36$, and $w=10$.}
\label{fig:RegimeT1T2}
\end{figure*}

First, when trustees are surrounded by I, U earns an immediate payoff of 3, exceeding the T payoff of 1.92. However, a newly converted U player with 100 preceding T payoffs has an average of only $[100\times1.92+3]/101\simeq1.93$ after adding its current U payoff [Fig.~\ref{fig:ExTrusteeGood}(b)]. This averaging substantially reduces the payoff advantage of U over T and slows U propagation. Where N is available to imitate, withdrawal of investment can further reduce the payoff source supporting U.

Second, at an I\&T--N\&U boundary, the pioneering expansion of T creates favorable conditions for I, but trustee memory also slows this process. A newly converted T player retains 100 preceding zero payoffs under U and adds its current payoff of 0.96 as the 101st observation, giving an average of $0.96/101\simeq0.0095$ [Fig.~\ref{fig:ExTrusteeGood}(c)]. The smaller payoff advantage delays further T expansion and the subsequent spread of I into N.

These opposing propagation effects jointly influence trust, with the baseline scans showing an overall promoting effect of trustee memory. The interface measurements in Sec.~\ref{sm_mechanism} of the Supplemental Material show that increasing $T_2$ from 0 to 20 at $T_1=0$ reduces the U-front speed in an all-I environment by 36.6\%. Single-mutant tests in Sec.~\ref{sec:sm_q3_invasion} further show that longer trustee memory lowers the observed U-fixation frequency and delays successful invasion. With continuous mutation in both roles, longer trustee memory still raises investment. Its promoting effect therefore also occurs when new strategies can reappear.

\begin{figure*}[htbp]
    \centering
    \includegraphics[width=\textwidth]{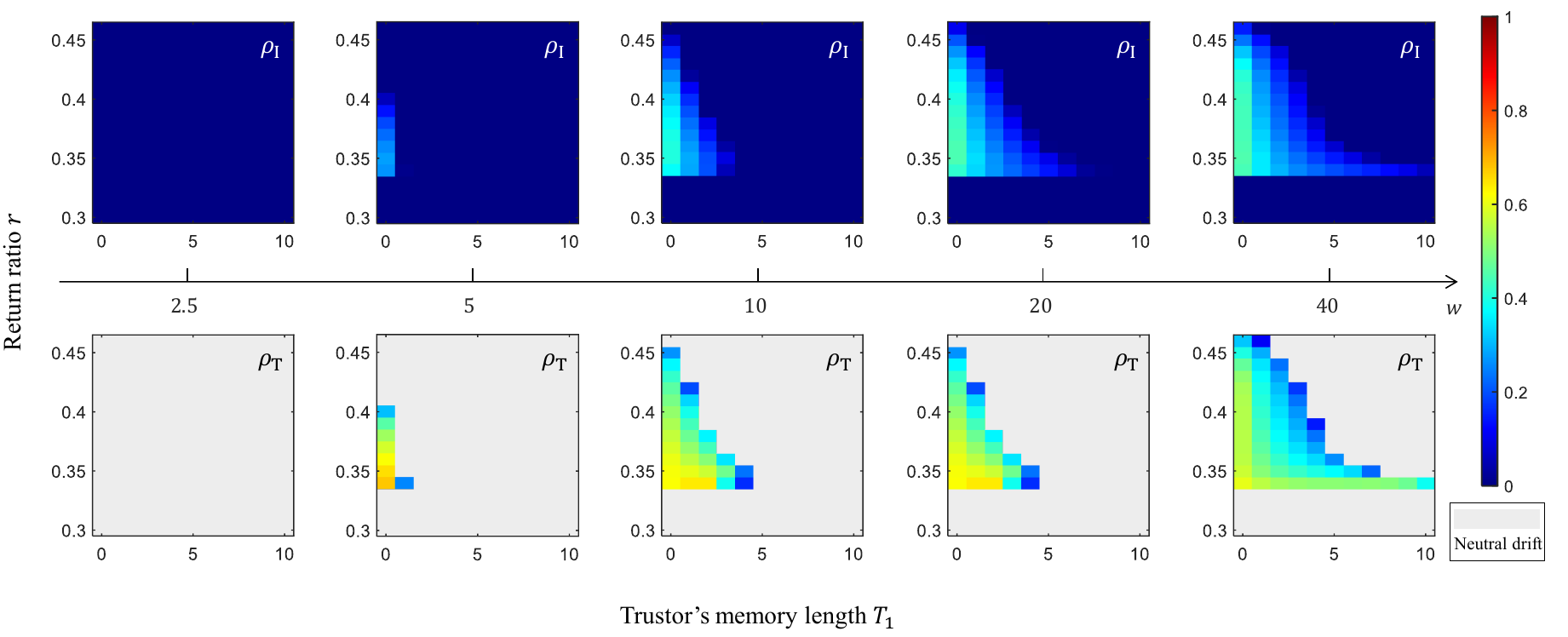}
    \caption{\textbf{The effect of trustor memory is robust with respect to Fermi selection intensities.} Single-run heatmaps of the stationary proportions $\rho_\text{I}$ (top row) and $\rho_\text{T}$ (bottom row) in the $(T_1,r)$ plane at different selection intensities $w$. The sampling grids are $T_1=0,1,\ldots,10$, $r=0.30,0.31,\ldots,0.46$, and $w\in\{2.5,5,10,20,40\}$, with $T_2=0$ and $L=600$. The trust-supporting region changes with selection intensity, while the suppressive effect of trustor memory remains visible. Gray regions denote neutral trustee dynamics in the absence of investment.}
    \label{fig:RobustW}
\end{figure*}

\subsection{Combined memory effects of trustors and trustees}

Having established that, in isolation, trustor memory suppresses trust whereas trustee memory promotes it, we now examine how these effects interact across the $(T_1,T_2)$ parameter space. We first use $r=0.36$ and $w=10$, then examine different return ratios and selection intensities. This baseline return ratio lies within the intermediate-return interval $1/3<r<4/9$ discussed in our earlier lattice study~\cite{Zha26}.

Figure~\ref{fig:T1T2}(a)--(b) compares the stationary proportions $\rho_\text{I}$ and $\rho_\text{T}$ as trustor memory varies under different choices of trustee memory. When $T_2=0$, investment declines sharply with $T_1$ and disappears near $T_1=4$. Introducing trustee memory sustains investment along the other paths shown, demonstrating that trustee memory can compensate for the suppressive effect of trustor memory. After investment disappears and earlier payoffs leave memory, trustees can still undergo neutral drift, so a residual $\rho_\text{T}$ does not imply continuing investment.

To examine the temporal development of this compensation, we fix $T_1=4$ and vary $T_2$. Figure~\ref{fig:T1T2}(c)--(d) shows that introducing trustee memory raises investment and trustworthiness after the initial decline, with larger $T_2$ producing more pronounced recovery. The recovery occurs on a timescale of $t\sim10^2$--$10^3$ rounds for the curves shown, substantially later than the initial decline.

The maps in Fig.~\ref{fig:T1T2}(e)--(f) provide an overview of the joint memory effects over $T_1,T_2=0,1,\ldots,30$. Elevated investment is concentrated where trustor memory is shorter and trustee memory is longer. To determine how far this compensation extends in trustor memory, Fig.~\ref{fig:RegimeT1T2} expands both memory axes to 100 and adds replicated cross-sections.

Figure~\ref{fig:RegimeT1T2}(a) distinguishes three investment regimes: no investment, $\rho_\text{I}=0$; low investment, $0<\rho_\text{I}\leq0.3$; and elevated investment, $\rho_\text{I}>0.3$. The extended map shows that longer trustee memory can both prevent investment collapse and extend elevated investment to larger trustor memory. Thus, the threshold near $T_1\approx4$ at $T_2=0$ is not an upper limit on elevated investment when trustee memory is present.

Figure~\ref{fig:RegimeT1T2}(b) tests the location of the 0.3 contour with 20 independent runs per point. Linear interpolation of the replicated means gives crossings at $T_1\simeq4.24$, 9.86, 14.55 and 18.35 for $T_2=20$, 53, 80 and 100, respectively. These results follow the single-run contour and demonstrate that trustee memory can sustain elevated investment at substantially larger trustor memory.

The region near investment extinction exhibits substantial stochasticity. At $T_1=10$, 30, 60 and 100, the survival fractions in Fig.~\ref{fig:RegimeT1T2}(c)--(f) rise over a range of $T_2$. The first empirical 10--90\% span is approximately 1.68 at $T_1=10$; the lower bounds for the other cuts are 3.60, 14 and 14 because their 10\% crossings lie outside the sampled windows. Figure~\ref{fig:RegimeT1T2} therefore describes this transition region through replicated survival probabilities instead of a single deterministic solid extinction boundary.

Simulations at different Fermi selection intensities further test the suppressive effect of trustor memory. Figure~\ref{fig:RobustW} shows that selection intensity changes the ranges of return ratios and memory lengths supporting trust, while the suppression of investment by longer trustor memory remains visible. In the update rule, memory averaging attenuates recent payoff changes, whereas stronger selection increases sensitivity to a given payoff difference; together, these effects influence strategy propagation and the range supporting investment.

To test the joint memory effects, we scan $T_1,T_2=0,1,\ldots,30$ for all 25 combinations of $r\in\{0.34,\allowbreak 0.36,\allowbreak 0.40,\allowbreak 0.42,\allowbreak 0.46\}$ and $w\in\{2.5,\allowbreak 5,\allowbreak 10,\allowbreak 20,\allowbreak 40\}$. At $L=300$, each cell uses the structured strategy preparation of Sec.~\ref{sec:sm_q3_initialization} of the Supplemental Material and empty payoff histories, and shows the mean of three independent run averages over rounds 5001--10000; these scans do not stop when a single role becomes homogeneous. The results generally favor shorter trustor memory and longer trustee memory, while the extent and magnitude of elevated investment vary with $r$ and $w$ (Sec.~\ref{sm_joint_parameters}). The two asynchronous updating schemes in Sec.~\ref{sm_async} likewise preserve the opposite qualitative effects of the two memories.

Taken together, shorter trustor memory favors the propagation of investment, whereas longer trustee memory slows the spread of untrustworthiness, producing a role-asymmetric effect of memory. The joint scans further show that investment depends on both memory lengths and the game parameters, with longer trustee memory compensating for part of the suppression caused by trustor memory. These conclusions concern the qualitative role effects on the checkerboard lattice within the parameter ranges and updating schemes examined here.

\section{Discussion}

In summary, by incorporating a memory mechanism into the spatial trust game, we provide a framework to study its evolutionary dynamics with asymmetric memory lengths. Our results show that lengthening trustors' memory of past payoffs hinders the emergence of trust, whereas lengthening trustees' memory promotes it. Payoff averaging attenuates recent payoff changes, producing an effect analogous to update inertia~\cite{wang2023evolution,wang2023inertia,wang2023conflict,wang2023greediness}. During the evolutionary process, this inertia can either preserve or delay changes in local strategy configurations, thereby affecting the proportion of investment strategies and the level of trust. Specifically, lengthening trustors' memory slows the propagation of investment, and can ultimately lead to the collapse of trust and trustworthiness. In contrast, lengthening trustees' memory slows the spread of untrustworthiness and helps preserve large regions of investment and return strategies, thereby facilitating the emergence of trust and trustworthiness. The mutation tests further show that longer trustee memory lowers the observed fixation frequency of newly introduced U and delays successful invasion, while also raising investment under continuous mutation in the tested settings (Sec.~\ref{sec:sm_q3_invasion} of the Supplemental Material).

Previous studies of the spatial trust game without a memory mechanism have shown that strong trust arises at moderate return ratios~\cite{wang2025inter}. In our model, increasing trustee memory allows trust to appear at higher values of $r$, while no investment is observed at the sampled values $r\leq1/3$, consistent with the immediate-payoff condition $r>1/3$ for I to outperform N against a trustworthy partner. Moreover, lengthening trustors' memory reduces the range of return ratios supporting trust when $T_2=0$. However, Fig.~\ref{fig:RegimeT1T2} shows that longer trustee memory can compensate for this suppressive effect and sustain elevated investment at larger $T_1$. Tests across different return ratios and selection intensities also support the same qualitative role dependence in the regions supporting investment (Sec.~\ref{sm_joint_parameters} of the Supplemental Material).

In our model, memory is a sliding average of payoffs and therefore depends explicitly on the time step. Synchronous updating lets us define memory length directly in terms of simulation rounds, and the limit $T_1=T_2=0$ recovers the synchronous version of the spatial trust game. The two asynchronous updating schemes tested at the baseline parameters preserve the opposite qualitative effects of trustor and trustee memory (Sec.~\ref{sm_async} of the Supplemental Material). The influence of updating schemes on collective behavior has also been examined in kinetic Ising systems~\cite{takeuchi2006ising,nareddy2020kinetic}. Tests with different population sizes and longer simulation times further support the main qualitative investment pattern over the tested ranges (Secs.~\ref{sm_size}--\ref{sm_time} of the Supplemental Material).

Current research on trust games often implements simplified forms of heterogeneity between trustors and trustees, such as role-switching over time~\cite{sigmund2010calculus}, differing strategy sets~\cite{lim2024truster}, and variation in interaction neighborhoods~\cite{masuda2014evolution}. These studies typically assume that individuals of the same role are homogeneous. Similarly, we distinguish memory lengths between trustors and trustees ($T_1$ and $T_2$), but all individuals of a given role share the same memory length. Admittedly, this departs from real-world scenarios, where memory varies even among individuals with the same role~\cite{fine2007rumor,posten2021trust}. Therefore, future work could explore game asymmetries and heterogeneities by investigating how memory heterogeneity among individuals with the same role affects trust. In addition, we currently compute payoffs within the memory window using a simple arithmetic mean. A more refined treatment could use weighted averages to represent temporally decaying payoff memory, as suggested by the Ebbinghaus forgetting curve~\cite{zhai2010effective,murre2015replication} and related evolutionary-game models~\cite{wang2016cooperation,liu2018preferential}. Beyond temporal decay, recent studies of investor memory suggest that individuals may selectively recall past investment outcomes or exhibit systematic bias~\cite{godker2025investor,jiang2025investor}. Incorporating such selective recall into spatial trust games would be a natural extension of the present baseline model.

Future work could also examine role-specific payoff memory in sender--receiver games~\cite{capraro2019lying,capraro2020lying} and human--AI interactions~\cite{han2026social}. Extensions to other network structures, including higher-order interactions~\cite{battiston2025higher}, would help clarify how interaction structure shapes these effects. Whether the same opposing memory effects persist beyond the present lattice trust game remains a question for future study. Taken together, these results show that memory does not play a uniform role in the spatial trust game studied here. The same history-dependent mechanism can either hinder or promote trust, depending on whether it acts on trustors or trustees, highlighting the importance of role asymmetry when interpreting memory-based trust dynamics.

\begin{acknowledgments}
We would like to thank Prof. Ivan Bonamassa for his constructive comments and valuable feedback. This work was supported by the National Science and Technology Major Project for Brain Science and Brain-like Intelligence Technology (2025ZD0215700), the National Natural Science Foundation of China (72421002, 72401287), the Major Program of Xiangjiang Laboratory (24XJJCYJ01001), the Natural Science Foundation of Jiangsu Province (BK20261627), the Program of National Natural Science Foundation of China (12626216), the Fundamental Research Funds for the Central Universities (30926010516), and the Stability Support Program for Basic Research (WZJC202601001).

The authors declare that they have no conflict of interest.
\end{acknowledgments}

\section*{Data Availability}
The data and simulation code supporting this study are available from Chaoqian Wang or Xin Lu.

%

\onecolumngrid
\newpage
\clearpage
\setcounter{page}{1}
\setcounter{section}{0}
\setcounter{figure}{0}
\setcounter{table}{0}
\setcounter{equation}{0}
\renewcommand{\thepage}{S\arabic{page}}
\renewcommand{\thesection}{S\arabic{section}}
\renewcommand{\thefigure}{S\arabic{figure}}
\renewcommand{\thetable}{S\arabic{table}}
\renewcommand{\theequation}{S\arabic{equation}}
\renewcommand{\theHsection}{supp.\arabic{section}}
\renewcommand{\theHfigure}{supp.\arabic{figure}}
\renewcommand{\theHtable}{supp.\arabic{table}}
\renewcommand{\theHequation}{supp.\arabic{equation}}

\hypertarget{supplement}{}
\pdfbookmark[0]{Supplemental Material}{supplement-title}
\begin{center}
  {\large\bfseries Supplemental Material\par}
  \medskip
  {\bfseries Forgetful trustors and mindful trustees: a path to trustworthiness on square lattices\par}
\end{center}

\section{Finite-size dependence}\label{sm_size}

\begin{figure}[htbp]
    \centering
    \includegraphics[width=\textwidth]{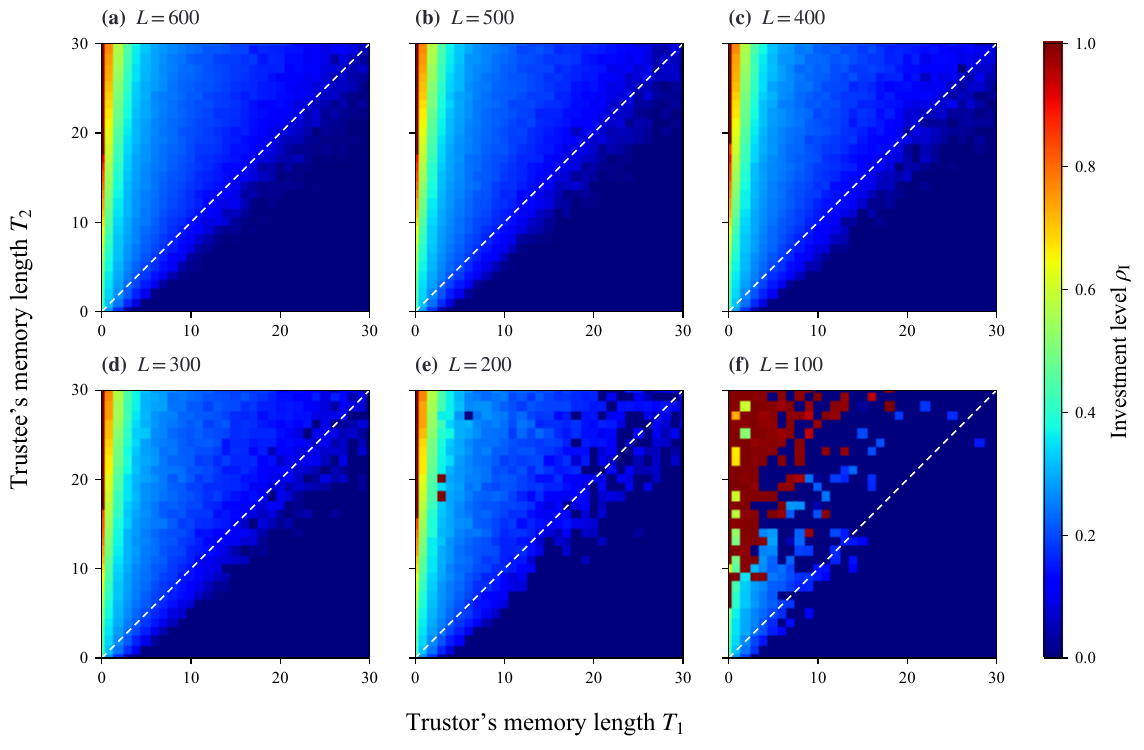}
    \caption{\textbf{Qualitative robustness of memory effects across lattice sizes.}
    (a)--(f)~Investment maps for $L=600$, 500, 400, 300, 200, and~100,
    respectively, on the grid $T_1,T_2=0,1,\ldots,30$.
    Each point uses one run with the default independent random initialization
    and the averaging and stopping protocol in Sec.~\ref{sec_model} of the main text.
    All maps share the same color scale; dashed diagonals mark $T_1=T_2$.
    The main investment pattern is retained over $L=200$--600,
    whereas $L=100$ shows pronounced finite-size effects.
    All panels use $r=0.36$ and $w=10$.}
    \label{figS:size}
\end{figure}

We compared six lattice sizes at $r=0.36$ and $w=10$ to test whether the memory effects reported in the main text change with population size. Figure~\ref{figS:size}(a)--(e) shows that the main qualitative pattern is retained at $L=200$, 300, 400, 500, and~600: elevated investment is concentrated where trustor memory is short and trustee memory is longer. The fraction of grid points with $\rho_{\mathrm I}>0.3$ varies only between $12.6\%$ and $13.0\%$ across these five sizes. In contrast, the $L=100$ map [Fig.~\ref{figS:size}(f)] departs markedly from this pattern, showing strong finite-size effects in the smaller population.

\begin{figure}[htbp]
    \centering
    \includegraphics[width=0.8\textwidth]{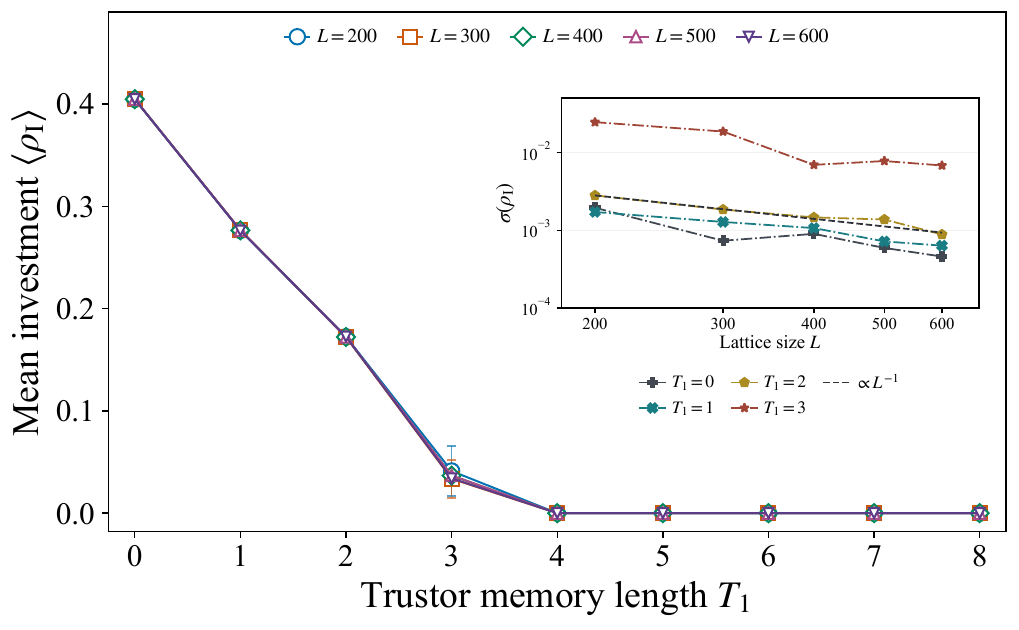}
    \caption{\textbf{Replicated investment curves across lattice sizes.}
    Main plot: investment versus $T_1=0,1,\ldots,8$ at $T_2=0$ for
    $L=200$, 300, 400, 500, and~600. Each run is first averaged over
    rounds 5001--10000; symbols and error bars show the mean and one
    sample standard deviation across 20 independent runs.
    Nested hollow symbols show overlapping measurements; lines guide the eye.
    Inset: run-to-run standard deviations for $T_1=0,1,2,3$ on logarithmic axes.
    The dashed $L^{-1}$ reference is anchored at $L=200$, $T_1=2$ and is not a fit.
    Numerical standard deviations and fitted exponents are given in Table~\ref{tabS:sigma}.
    All simulations use independent random initialization, initially empty
    payoff histories, $r=0.36$, and $w=10$.}
    \label{figS:size_replicates}
\end{figure}

Figure~\ref{figS:size_replicates} further tests this size robustness with replicated simulations. At $T_2=0$, we performed 20 independent runs at each $T_1=0,1,\ldots,8$ for $L=200$, 300, 400, 500, and~600. The main plot shows the run-to-run means and standard deviations of investment averaged over rounds 5001--10000. All five curves show suppression of investment with increasing trustor memory, with nearly coincident means for $T_1\leq2$. The inset and Table~\ref{tabS:sigma} show that, for $T_1\leq2$, run-to-run standard deviations are below $0.003$ and generally decrease with size; fits of $\sigma(\rho_{\mathrm I})\propto L^{-\beta}$ are compatible with $\beta=1$.

\begin{table}[htbp]
\caption{Run-to-run standard deviation of the investment fraction averaged
over $t=5001,\ldots,10^4$, from 20~independent runs per point at $T_2=0$
and $r=0.36$. The last row gives the exponent and its 95\% confidence
interval from a least-squares fit of $\log\sigma$ against $\log L$
for $T_1=0,1,2$. The $T_1=3$ column illustrates the greater variability
near extinction.}
\label{tabS:sigma}
\begin{ruledtabular}
\begin{tabular}{lcccc}
 & $T_1=0$ & $T_1=1$ & $T_1=2$ & $T_1=3$ \\
\hline
$L=200$ & $0.00194$ & $0.00171$ & $0.00279$ & $0.0243$ \\
$L=300$ & $0.00073$ & $0.00128$ & $0.00184$ & $0.0184$ \\
$L=400$ & $0.00090$ & $0.00106$ & $0.00146$ & $0.0069$ \\
$L=500$ & $0.00059$ & $0.00072$ & $0.00137$ & $0.0077$ \\
$L=600$ & $0.00046$ & $0.00063$ & $0.00088$ & $0.0068$ \\
\hline
$\beta$ & $1.16\ [0.26,2.07]$ & $0.93\ [0.61,1.25]$
        & $0.95\ [0.53,1.36]$ & --- \\
\end{tabular}
\end{ruledtabular}
\end{table}

Together, these size checks support the robustness of the main memory-dependent investment pattern over $L=200$--$600$, with pronounced finite-size effects at $L=100$. This conclusion concerns the qualitative pattern, whereas individual outcomes near extinction still vary with size and run. The early single-run maps did not retain their random seeds, but a seeded check at five points of the $L=200$ map, with 10 runs per point, places all original values within $1.4$ standard deviations of the replicated means, indicating that the results do not depend on the particular seed. Further observation-time and independent-run checks are reported in Sec.~\ref{sm_time}. After investment disappears and earlier nonzero payoffs leave the memory windows, residual $T$ frequencies reflect neutral drift rather than functional trustworthiness.

\section{Observation time and independent-run variability}\label{sm_time}

We used two complementary checks of observation-time dependence: a comparison of equal-length measurement windows on a broad parameter grid, and single runs continued to $10^5$~rounds at four selected points. Both checks use $L=600$, $r=0.36$, and $w=10$.
\begin{figure}[htbp]
    \centering
    \includegraphics[width=\textwidth]{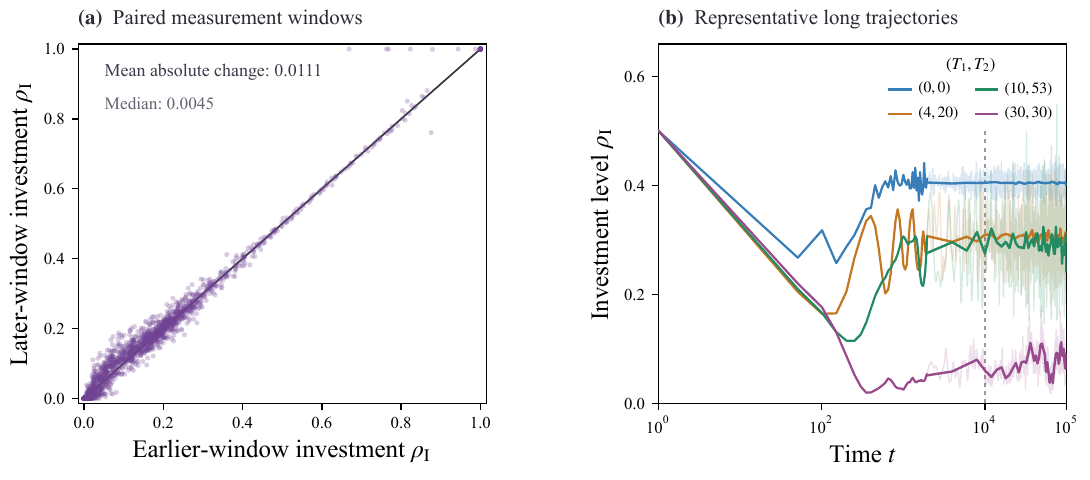}
    \caption{\textbf{Sensitivity of investment levels to observation time.} (a)~Paired measurement windows. The averages over $t=5001,\ldots,10000$ (horizontal axis) and $t=15001,\ldots,20000$ (vertical axis) are compared within the same run at each of 2601~grid points. The line is the identity reference. The mean and median absolute changes are 0.0111 and 0.0045, respectively. (b)~Representative investment trajectories from runs continued to $10^5$~rounds at $(T_1,T_2)=(0,0)$, $(4,20)$, $(10,53)$, and $(30,30)$. Each curve represents one stored run. Faint lines show all stored samples, recorded every 50~rounds, and reveal temporal fluctuations rather than uncertainty across runs. Dark lines show the stored trajectory up to $t=1000$ and averages of the stored samples in successive 2000-round bins thereafter (the final bin is shorter). The horizontal axis is logarithmic, and the vertical dashed line marks $t=10^4$. Both panels use $L=600$, $r=0.36$, and $w=10$.}
    \label{figS:time}
\end{figure}

Figure~\ref{figS:time}(a) shows that extending the simulations from $10^4$ to $2\times10^4$ rounds largely preserves the investment pattern. We compare averages over rounds 5001--10000 and 15001--20000 within the same run at each point of the grid $T_1,T_2=0,2,\ldots,100$. The points cluster tightly around the identity line. The mean absolute change is 0.0111 and the median is 0.0045, comparable to the difference of 0.0122 between independent runs. Moreover, 99.4\% of the grid points retain their classification relative to $\rho_{\mathrm I}=0.3$. These results support the adequacy of $10^4$ rounds for identifying the main regions of elevated and lower investment at the tested parameters.

Figure~\ref{figS:time}(b) shows the time dependence of single runs continued to $10^5$~rounds at four memory pairs. At $(0,0)$ and $(4,20)$, the binned trajectories are essentially flat after $t=10^4$. At $(10,53)$, the trajectory fluctuates about a roughly constant level. At $(30,30)$, investment is low and keeps rising slowly beyond $10^4$ rounds, but it remains well below $\rho_{\mathrm I}=0.3$. Thus $10^4$ rounds are enough to classify this point as low-investment, but not to give a converged value of $\rho_{\mathrm I}$ there. We therefore report low-investment values at large memory lengths as finite-time measurements.

Extending the replicated size scans to $2\times10^4$ rounds also supports the strong suppression of investment near $T_1=4$ at $T_2=0$. This is the smallest tested $T_1$ for which investment disappears in all 20 runs at every tested size from $L=200$ to 600. At $T_1=3$, extinction occurs in 8/20 and 2/20 runs at $L=200$ and 300, respectively, and in none at the larger sizes. Some near-extinction values retain observation-window dependence: at $L=400$ and $(T_1,T_2)=(3,0)$, mean investment increases from $0.0368\pm0.0069$ to $0.0464\pm0.0076$ between the two windows. These endpoint checks support the operational extinction threshold at $T_1=4$ over the tested sizes and duration.

Overall, the duration checks support the use of $10^4$ rounds for the main qualitative investment pattern at $r=0.36$ and $w=10$. Extending the observation time does not alter that pattern, although pointwise values in slowly relaxing regions remain finite-time measurements.

\section{Robustness to the initial spatial preparation}
\label{sec:sm_q3_initialization}

\begin{figure}[htbp]
\centering
\includegraphics[width=\textwidth,height=0.53\textheight,keepaspectratio]{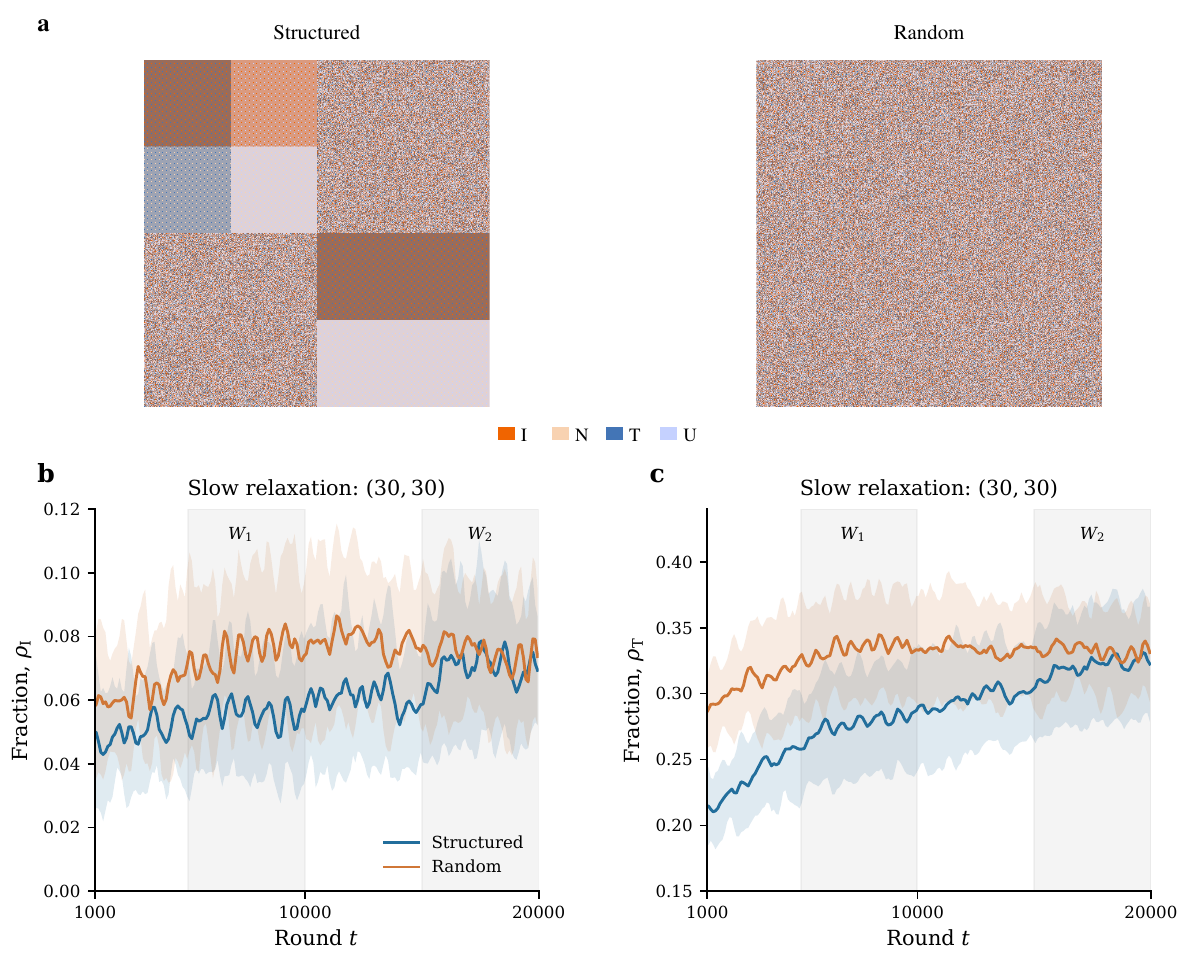}
\caption{\textbf{Initial spatial preparations and relaxation dynamics.}
(a) Structured (left) and independently randomized (right) initial strategy configurations.
(b,c) Investment and trustworthy fractions, respectively, for the slowly relaxing case $(T_1,T_2)=(30,30)$.
Trajectories are averaged in nonoverlapping 100-round bins; lines and bands show the mean and one sample standard deviation across 20 runs.
Gray intervals mark $W_1$ and $W_2$.
All simulations use $r=0.36$, $w=10$, $L=600$, and 20000 rounds.}
\label{fig:sm_q3_initialization}
\end{figure}

We compare independent random and structured initializations to assess the robustness of the main investment results to the initial spatial arrangement while keeping the expected initial strategy fractions fixed. In the random preparation, each trustor chooses I or N with equal probability, and each trustee chooses T or U with equal probability. The structured preparation is shown in Fig.~\ref{fig:sm_q3_initialization}(a). With row and column indices $i,j=1,\ldots,L$, trustors in the upper-left quadrant use I for $i\leq L/4$ and N otherwise; trustees there use T for $j\leq L/4$ and U otherwise. In the lower-right quadrant, rows $L/2<i\leq3L/4$ contain I and T, and the remaining rows contain N and U. The other two quadrants are initialized independently at random. Both preparations therefore have expected initial fractions $\rho_{\mathrm I}=\rho_{\mathrm T}=1/2$.

We test the six memory pairs listed in Table~\ref{tab:sm_q3_initialization} at $r=0.36$, $w=10$, and $L=600$, with 20 independent runs per preparation at each pair. Each run continues for 20000 rounds without stopping when one role becomes homogeneous. We compare the observation windows $W_1=[5001,10000]$ and $W_2=[15001,20000]$; the table summarizes investment within $W_1$.

\begin{table}[htbp]
\centering
\caption{\textbf{Investment levels under two initial spatial preparations.} Values are means $\pm$ one sample standard deviation across 20 independent run averages of the investment fraction over rounds 5001--10000. Both preparations use initially empty payoff histories, with $L=600$, $r=0.36$, and $w=10$.}
\label{tab:sm_q3_initialization}
\small
\begin{ruledtabular}
\begin{tabular}{ccc}
$(T_1,T_2)$ & Structured: $\overline{\rho}_\text{I}$ & Random: $\overline{\rho}_\text{I}$ \\
\hline
$(0,25)$  & $0.9982\pm0.0080$ & $1.0000\pm0.0000$ \\
$(1,10)$  & $0.4505\pm0.0017$ & $0.4507\pm0.0013$ \\
$(4,25)$  & $0.3363\pm0.0039$ & $0.3362\pm0.0042$ \\
$(10,15)$ & $0.1850\pm0.0042$ & $0.1845\pm0.0038$ \\
$(25,5)$  & $0.0000\pm0.0000$ & $0.0000\pm0.0000$ \\
$(30,30)$ & $0.0556\pm0.0114$ & $0.0751\pm0.0177$ \\
\end{tabular}
\end{ruledtabular}
\end{table}

The investment levels in $W_1$ agree closely between the two preparations at five of the six tested memory pairs (Table~\ref{tab:sm_q3_initialization}). The mean investment fractions are nearly identical at $(1,10)$, $(4,25)$, and $(10,15)$; both preparations lose investment at $(25,5)$, and all runs eventually reach complete investment at $(0,25)$. Thus, substantially different initial spatial configurations yield similar investment outcomes at these parameter pairs.

A more pronounced finite-time difference in investment occurs at $(30,30)$, where relaxation is slow [Fig.~\ref{fig:sm_q3_initialization}(b,c)]. The structured and random investment means change from 0.0556 and 0.0751 in $W_1$ to 0.0701 and 0.0749 in $W_2$. The corresponding trustworthy fractions change from 0.2769 and 0.3342 to 0.3204 and 0.3327. For both observables, the difference between preparations is substantially smaller in the later window, consistent with slow relaxation. These finite-time data do not establish identical asymptotic states.

At $(0,25)$, the preparations also differ in trustee fixation outcomes, although all runs reach full investment: structured initialization yields 19 all-I\&T and one all-I\&U outcome, whereas random initialization yields 13 and seven, respectively. Taken together, these comparisons support the robustness of the main investment pattern to the two tested spatial preparations, with differences at particular tested pairs in relaxation dynamics and trustee fixation outcomes. Tests of initial strategy frequencies under continuous mutation are reported in Sec.~\ref{sm_mutation_selection}.

To further characterize the mutation-free terminal outcomes, we use the structured preparation above and record 30 independent runs at each $T_1=0,1,2,3$ and $T_2=18,26$, with $L=600$, $r=0.36$, $w=10$, and 20000 rounds. Runs continue without stopping at fixation of one role; absorption requires both role fractions to be endpoints. Table~\ref{tab:sm_q3_fixation} reports the resulting counts. All-I\&U outcomes arise when N is lost before U fixes, because imitation alone cannot restore an absent strategy. They therefore do not establish that I is a best response to U. The tests with continuous mutation in Sec.~\ref{sec:sm_q3_invasion} address this limitation by allowing both roles to reintroduce missing strategies.

\begin{table}[htbp]
\centering
\caption{\textbf{Terminal configurations within the original memory range.}
Counts out of 30 independent runs at each memory pair after 20000
rounds. No all-N\&T or all-N\&U endpoint was observed in these 240 runs.
``Not absorbed'' refers only to the finite observation window.}
\label{tab:sm_q3_fixation}
\begin{ruledtabular}
\begin{tabular}{ccccc}
$T_1$ & $T_2$ & All I\&T & All I\&U & Not absorbed \\
\hline
0 & 18 & 18 & 5 & 7 \\
0 & 26 & 25 & 5 & 0 \\
1 & 18 & 0 & 0 & 30 \\
1 & 26 & 0 & 0 & 30 \\
2 & 18 & 0 & 0 & 30 \\
2 & 26 & 0 & 0 & 30 \\
3 & 18 & 0 & 0 & 30 \\
3 & 26 & 0 & 0 & 30 \\
\end{tabular}
\end{ruledtabular}
\end{table}

\section{Robustness of memory effects to asynchronous updating}
\label{sm_async}

\begin{figure}[htbp]
\centering
\includegraphics[width=\textwidth]{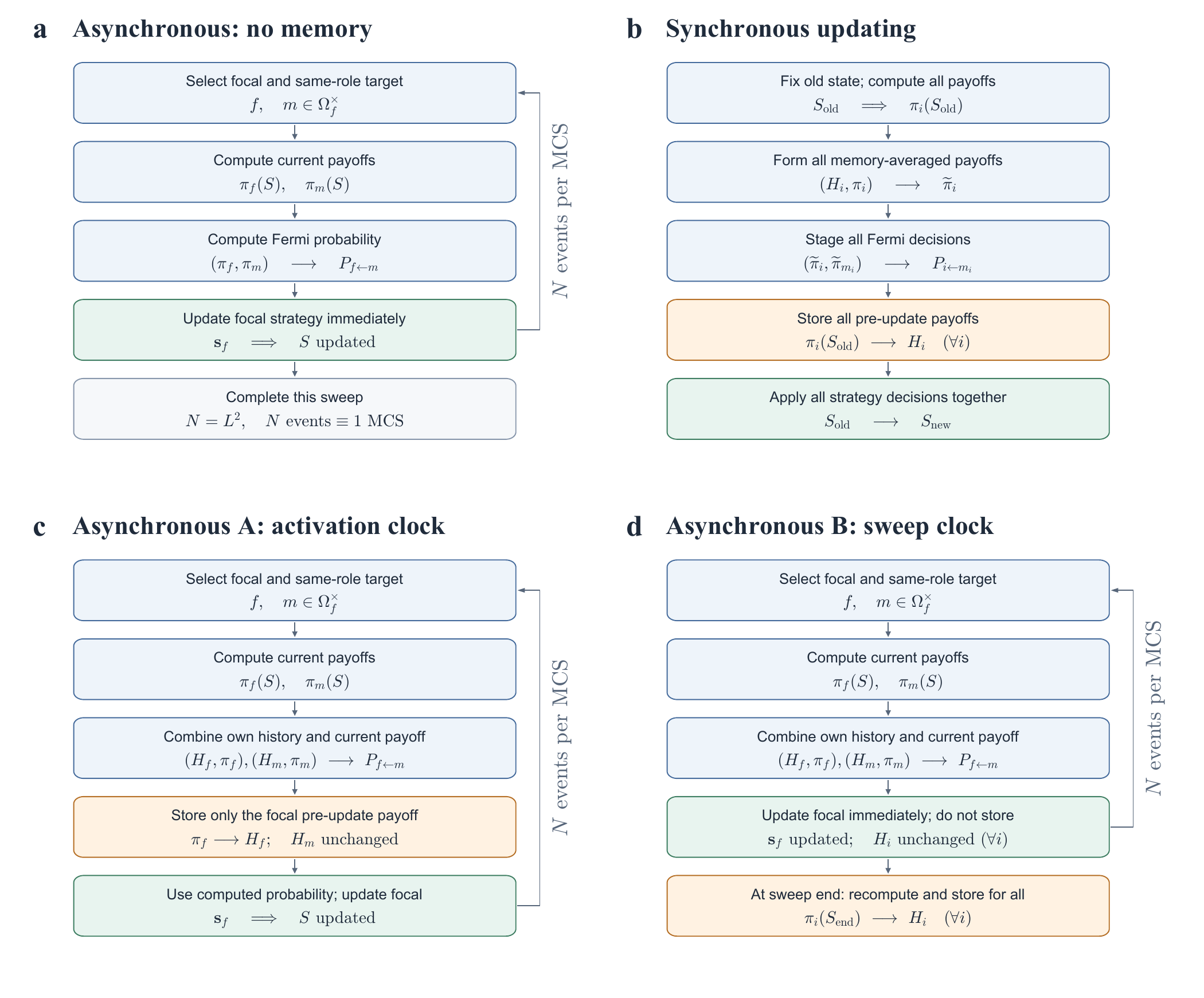}
\caption{\textbf{Strategy updating and payoff-history storage.} (a) Memoryless asynchronous imitation. (b) Synchronous imitation with payoff memory: all payoffs and decisions use the round-start configuration, followed by payoff storage and simultaneous strategy updates. (c) Asynchronous scheme~A: after comparison, only the focal player's pre-update payoff is stored, and its strategy decision takes effect immediately; histories advance on individual activation clocks. (d) Asynchronous scheme~B: strategy decisions take effect at each event, while all players' sweep-end payoffs are stored once per sweep. Histories start empty and remain attached to individuals after strategy changes. Detailed definitions are given in Sec.~\ref{sm_async}.}
\label{figS:updateclocks}
\end{figure}

The main-text parameter scans use synchronous updating, which aligns payoff collection and strategy updating within each round and provides a common time scale for comparing memory lengths across individuals. Here we test whether the main conclusion depends on this updating convention by considering two asynchronous schemes. Across the parameter range examined, the opposing effects of trustor and trustee memory persist under both synchronous and asynchronous updating: longer trustor memory suppresses investment, whereas longer trustee memory promotes it. The updating convention and the clock used to record payoff histories can change quantitative features, including the threshold for investment extinction, without changing this central qualitative conclusion.

In both asynchronous schemes, each elementary update selects a focal player $f$ uniformly at random with replacement and then selects an imitation target $m$ uniformly from its four same-role learning neighbors $\Omega_f^{\times}$. Both current payoffs are calculated from the configuration $S$ immediately before this update. We write $N=L^2$ for the population size; $N$ elementary updates constitute one Monte Carlo sweep (MCS). An individual may therefore be selected more than once or not at all during a sweep. The game, role assignment, payoff definition, learning neighborhood, and Fermi rule are the same as in the synchronous baseline; the two asynchronous schemes differ in how payoff histories are recorded. We use $s_i$ for individual $i$'s strategy and $S$ for the configuration of all strategies.

Let $H_i=(h_{i,1},\ldots,h_{i,n_i})$ denote individual $i$'s ordered queue of stored payoff observations immediately before a comparison, with $h_{i,1}$ the oldest entry and $n_i=|H_i|\leq T_{k(i)}$. Here $k(i)=1$ for a trustor and $k(i)=2$ for a trustee. Histories start empty. The current payoff $\pi_i(S)$ is evaluated separately and combined with the stored observations to give the comparison payoff
\begin{equation*}
\widetilde{\pi}_i=\frac{\pi_i(S)+\displaystyle\sum_{\ell=1}^{n_i}h_{i,\ell}}{n_i+1},\qquad 0\leq n_i\leq T_{k(i)}.
\end{equation*}

The empty sum is zero. A full comparison window therefore contains $T_{k(i)}$ stored payoffs plus the current payoff, consistently with the main-text convention. At $T_{k(i)}=0$, $H_i$ remains empty and $\widetilde{\pi}_i=\pi_i(S)$. The focal player adopts the target's strategy with Fermi probability
\begin{equation*}
P_{f\leftarrow m}=\left\{1+\exp\!\left[w\left(\widetilde{\pi}_f-\widetilde{\pi}_m\right)\right]\right\}^{-1}.
\end{equation*}

Whenever a payoff is appended to $H_i$, only its most recent $T_{k(i)}$ entries are retained for subsequent comparisons. Arrows into $H_i$ in Fig.~\ref{figS:updateclocks} denote this append-and-retain operation. Strategy changes neither reset an individual's history nor copy the imitation target's history.

\begin{figure}[htbp]
\centering
\includegraphics[width=\textwidth]{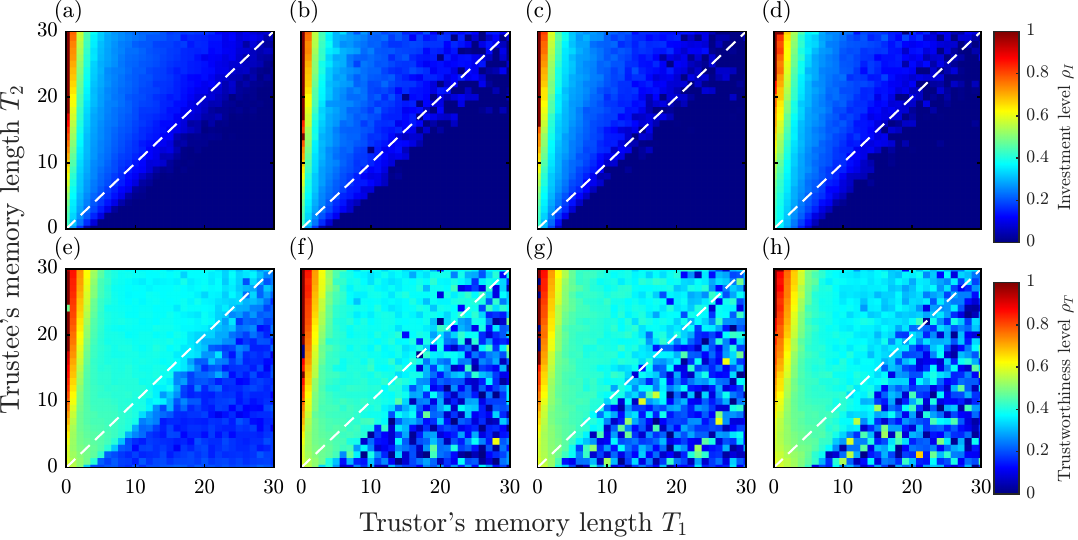}
\caption{\textbf{The opposing effects of memory persist under synchronous and asynchronous updating.} Time-averaged investment $\rho_{\mathrm{I}}$ (top row) and trustworthiness $\rho_{\mathrm{T}}$ (bottom row) in the $(T_1,T_2)$ plane at $r=0.36$ and $w=10$. (a),(e) Synchronous updating at $L=600$. (b),(f) Synchronous updating at $L=200$. (c),(g) Asynchronous scheme~A, with memory recorded on individual activation clocks, at $L=200$. (d),(h) Asynchronous scheme~B, with memory recorded once per Monte Carlo sweep, at $L=200$. All updating schemes preserve the same broad trend: longer trustor memory suppresses investment, whereas longer trustee memory promotes it, although the location of investment extinction can shift. Each parameter point uses one run. The additional $L=200$ comparisons use structured initialization, disable early stopping, and average records 5001--10000 (configurations for the synchronous control; completed sweeps for the asynchronous schemes). The $L=600$ reference retains the main-text measurement protocol. White dashed lines indicate $T_1=T_2$. Fluctuations in $\rho_{\mathrm{T}}$ within investment-free regions arise from neutral drift and are more pronounced at $L=200$.}
\label{figS:asynccmp}
\end{figure}

Figure~\ref{figS:updateclocks} compares the updating conventions. Panel~(a) shows memoryless asynchronous updating. In the synchronous baseline [panel~(b)], all current payoffs and imitation decisions use the same round-start configuration $S_{\mathrm{old}}$. Every individual independently selects one of its four same-role diagonal neighbors with equal probability, and a separate uniform random draw determines whether it copies that neighbor's strategy according to the Fermi probability; $m_i$ denotes the target selected by individual $i$. All comparison payoffs and strategy decisions are evaluated before histories are modified. The round-start payoffs are then stored, and all strategy decisions are applied simultaneously to obtain $S_{\mathrm{new}}$. The simulation implementation uses NumPy random draws within Numba-compiled code. Setting $T_1=T_2=0$ recovers memoryless synchronous updating.

In scheme~A [panel~(c)], memory follows an individual activation clock. Both comparison payoffs and the Fermi probability are evaluated before either history is modified. Only the focal player's current, pre-update payoff is then appended to its own history, after which its strategy decision is applied immediately using the already evaluated probability. The target's history is not modified merely because it was selected as a target. An activation is recorded even if no strategy change occurs. Thus, the current payoff enters the comparison exactly once, and stored history advances only on the individual's own activations.

In scheme~B [panel~(d)], memory follows a sweep clock. The focal strategy decision takes effect immediately after each Fermi comparison. Histories remain unchanged during the $N$ elementary updates of a sweep, while current payoffs are recomputed at every event. After the sweep, all players' payoffs are recomputed from its final configuration $S_{\mathrm{end}}$ and appended to their respective histories, including those of individuals not selected in that sweep. These are sweep-end payoffs, not averages over the sweep. Although the expected number of activations per individual per MCS is one, equal queue capacities in schemes~A and~B do not imply equal observation times or identical memory processes. Both schemes reduce to memoryless asynchronous updating [panel~(a)] at $T_1=T_2=0$.

The additional $L=200$ synchronous and asynchronous comparison runs use the structured preparation defined in Sec.~\ref{sec:sm_q3_initialization}, with initially empty histories; these runs are an exception to the default random initialization. Early stopping is disabled. We retain 10000 recorded configurations for the synchronous control or 10000 completed sweeps for the asynchronous schemes and average the reported fractions over the last 5000 records. The synchronous records index the initial configuration by $t=1$, so 10000 recorded configurations correspond to 9999 strategy updates. The synchronous reference at $L=600$ retains the main-text measurement protocol.

Figure~\ref{figS:asynccmp} directly compares the updating schemes over $T_1,T_2=0,1,\ldots,30$ at $r=0.36$ and $w=10$. The synchronous results at $L=600$ [Fig.~\ref{figS:asynccmp}(a),(e)] and the synchronous control at $L=200$ [Fig.~\ref{figS:asynccmp}(b),(f)] exhibit the same broad pattern, which is also preserved by asynchronous schemes~A [Fig.~\ref{figS:asynccmp}(c),(g)] and~B [Fig.~\ref{figS:asynccmp}(d),(h)]. High investment is concentrated where trustor memory is short and trustee memory is long. In particular, increasing $T_1$ suppresses investment at $T_2=0$, whereas increasing $T_2$ at $T_1=0$ raises investment toward full adoption. The heat maps therefore show directly that the opposing effects of trustor and trustee memory are not specific to synchronous updating.

The corresponding trustworthiness maps show a consistent broad pattern in regions where investment persists. In investment-free regions, neutral drift between T and U produces scattered values of $\rho_{\mathrm{T}}$, with more pronounced fluctuations in the smaller $L=200$ systems. These fluctuations do not indicate sustained investment and do not alter the conclusion about the opposing effects of memory.

The influence of the updating convention is evident in quantitative locations rather than in the direction of the memory effects. For example, at $T_2=0$, the first sampled $T_1$ with zero recorded investment is $4$ under synchronous updating and scheme~A, but $6$ under scheme~B. These values are observed extinction thresholds in the present single-run scans under the specified initialization and observation protocol, rather than precisely established critical points. The shift from $4$ to $6$ leaves intact both the suppression of investment by trustor memory and the complementary promotion of investment by trustee memory. Thus, within the parameter range examined here, the paper's main qualitative conclusion about memory is robust to synchronous updating and both asynchronous schemes, while the numerical thresholds can depend on the updating and history-storage conventions.

\section{Trustee memory slows invasion and sustains investment under mutation}
\label{sec:sm_q3_invasion}
\label{sm_mutation_selection}

Trustee memory has two complementary effects when missing strategies can reappear: it slows the invasion of an introduced untrustworthy strategy and supports higher investment under continuous mutation. These tests extend the main-text results beyond imitation-only dynamics, in which the loss of a strategy is irreversible and homogeneous outcomes are absorbing. All mutation experiments use $L=300$, $r=0.36$, $w=10$, and the same checkerboard roles, neighborhoods, and synchronous Fermi rule as the baseline model. Payoff histories remain attached to individuals after every strategy change.

\begin{figure}[htbp]
\centering
\includegraphics[width=\textwidth]{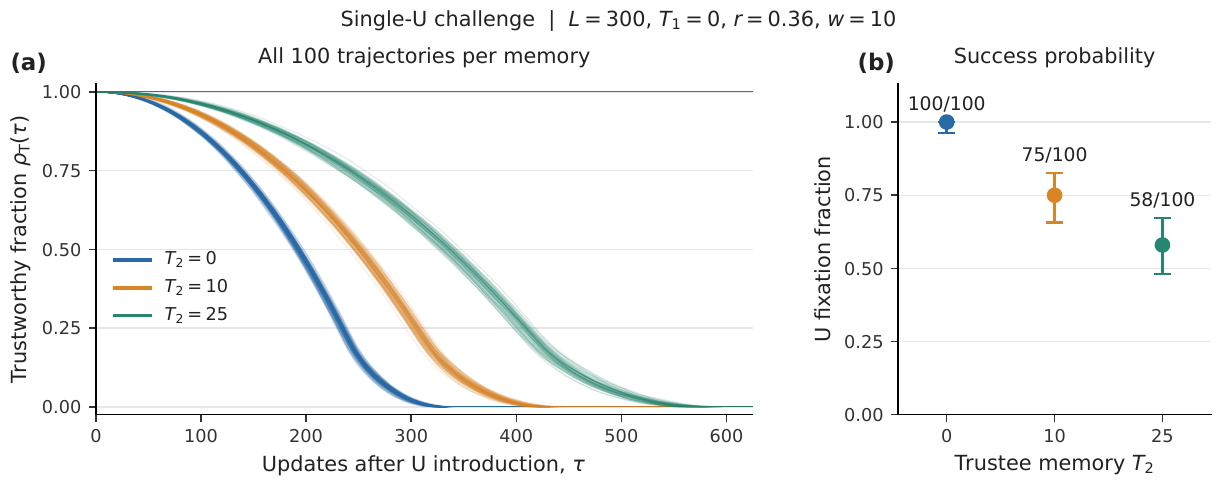}
\caption{\textbf{Trustee memory delays U invasion and lowers its observed success probability.}
A single U is introduced into mature all I\&T at $L=300$, $T_1=0$, $r=0.36$, and $w=10$, retaining its previous T payoff history; subsequent mutation is disabled.
(a) Instantaneous trustworthy fractions in all 100 runs at each $T_2$, starting from $\rho_{\mathrm T}(0)=1-1/45000$. Thin transparent lines include both successful invasions and U extinctions. Extinction paths overlap near one. After absorption, trajectories are extended at their exact absorbing values to the common plotting limit.
(b) U-fixation fractions, counts out of 100, and 95\% Wilson intervals. The memory settings are equally spaced categories.}
\label{fig:sm_q3_rare}
\end{figure}

We first introduce a single U into a mature all-I\&T population. Individual payoff histories are initially full, with every stored trustor payoff equal to $3r=1.08$ and every stored trustee payoff equal to $3(1-r)=1.92$. At $\tau=0$, one uniformly selected trustee changes from T to U while retaining its payoff history; subsequent mutation is disabled. Here $\tau$ counts completed updates after introduction. We use $T_1=0$ and $T_2\in\{0,10,25\}$, with 100 independent runs per setting. Each run stops when U disappears or occupies all trustee sites, or after $10^4$ updates.

The retained history attenuates the mutant's immediate payoff advantage. At the first comparison after introduction, its memory-averaged payoff is
\begin{equation}
\widetilde\pi_{\mathrm U}(1)
=\frac{T_2\,3(1-r)+3}{T_2+1}
=3(1-r)+\frac{3r}{T_2+1}.
\end{equation}
Thus, its initial advantage over resident T is $3r/(T_2+1)$, reduced by the factor $1/(T_2+1)$ relative to the memoryless case. This provides a direct mechanism through which trustee memory can slow the spread of a newly introduced U.

The simulations show both slower successful invasion and a lower observed fixation frequency [Fig.~\ref{fig:sm_q3_rare}]. U fixes in 100, 75, and 58 of the 100 runs at $T_2=0,10,25$, respectively; it disappears in all remaining runs. Conditional on fixation, the mean times increase from $331.08\pm4.32$ to $429.21\pm7.14$ and $578.12\pm9.56$ updates, where $\pm$ denotes the sample standard deviation across successful runs. All 300 runs resolve within 596 updates, so none is censored. Trustee memory therefore delays successful U invasion and reduces its observed probability, although it does not prevent every invasion. Since N is absent in this challenge, trustors remain I throughout; the measured response is the fate of U.

\begin{figure}[htbp]
\centering
\includegraphics[width=\textwidth,height=.53\textheight,keepaspectratio]{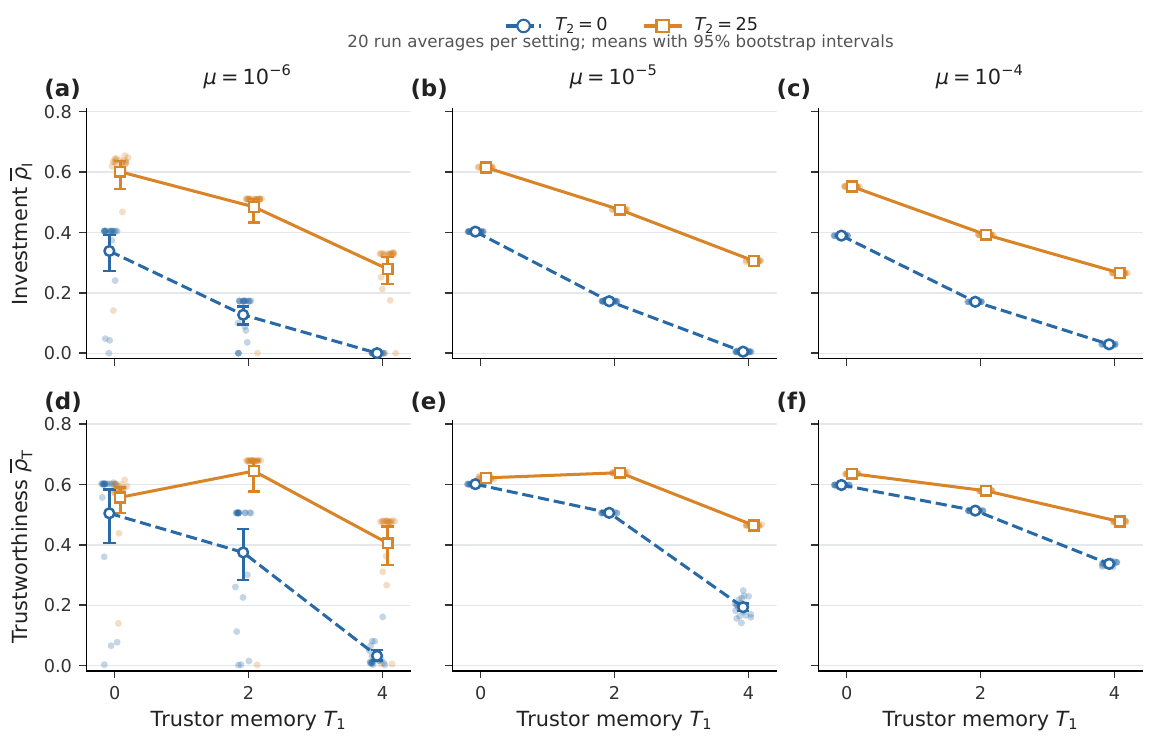}
\caption{\textbf{Trustee memory supports higher investment under continuous mutation.}
All runs start from mature all I\&T at $L=300$, $r=0.36$, and $w=10$. Both roles mutate after imitation with the probability above each column.
(a)--(c) Investment; (d)--(f) trustworthiness.
Each faint point is one of 20 independent run averages over updates 50001--100000. Large open symbols show ensemble means; error bars show 95\% percentile bootstrap intervals from 10000 resamples of the independent run averages.
Blue circles and dashed lines denote $T_2=0$; orange squares and solid lines denote $T_2=25$. Horizontal offsets separate observations, and lines guide the eye. These are finite-window measurements; the lowest mutation rate shows appreciable variability and slow relaxation at some settings.}
\label{fig:sm_q3_mutation}
\end{figure}

We next allow continuous mutation in both roles. After each synchronous imitation update, every site independently flips its resulting strategy with probability $\mu$: I$\leftrightarrow$N for trustors and T$\leftrightarrow$U for trustees, with payoff histories retained. These are binary flips. Allowing both roles to mutate lets investment respond to the reappearance of N as well as to changes among trustees. Starting from the same mature all-I\&T preparation, we test $T_1\in\{0,2,4\}$, $T_2\in\{0,25\}$, and $\mu\in\{10^{-6},10^{-5},10^{-4}\}$, with 20 independent runs at each of the 18 settings. Every run continues for $10^5$ updates without early stopping, because mutation removes the absorbing property of homogeneous configurations.

For strategy $k$, let $\rho_k^{(j)}(\tau)$ denote its fraction within the corresponding role in run $j$. We measure the average over the final 50000 updates,
\begin{equation}
\overline{\rho}_k^{(j)}
=\frac{1}{50000}\sum_{\tau=50001}^{100000}\rho_k^{(j)}(\tau),
\qquad k\in\{\mathrm I,\mathrm T\}.
\label{eq:sm_q3_window_average}
\end{equation}
The reported ensemble means are calculated across the 20 independent run averages at each setting.

Longer trustee memory supports higher investment at every tested trustor memory and mutation rate [Fig.~\ref{fig:sm_q3_mutation}(a)--(c)]. Increasing $T_2$ from 0 to 25 raises the mean investment in all nine comparisons, while increasing $T_1$ from 0 to 2 to 4 lowers it at either $T_2$. For example, at $\mu=10^{-5}$ and $T_1=0$, mean investment increases from approximately 0.403 to 0.615, with mean trustworthiness approximately 0.622 at $T_2=25$. The corresponding trustworthy fractions are shown in Fig.~\ref{fig:sm_q3_mutation}(d)--(f). The investment-promoting effect of trustee memory therefore persists when missing strategies continually reappear and cannot be attributed solely to absorbing all-I\&T fixation.

Additional controls support the robustness of these measurements to the initial preparation. At $\mu=10^{-5}$, we initialize I among trustors and T among trustees independently with probabilities $p=0.1,0.5,0.9$, using empty payoff histories. Each preparation has 20 runs at each of $(T_1,T_2)=(0,0),(0,25),(4,25)$, giving 180 additional runs with the same duration and averaging window. Despite different transients, the random and mature preparations yield similar late-window levels: the largest within-pair ranges of ensemble means across the four preparations are 0.00124 for investment and 0.00179 for trustworthiness. This comparison varies both the initial strategy fractions and the initial payoff histories.

The observation window nevertheless matters at low mutation rates. At $(T_1,T_2)=(4,25)$ and $\mu=10^{-6}$, mean investment increases from approximately 0.261 in updates 50001--75000 to 0.297 in updates 75001--100000, while trustworthiness increases from 0.381 to 0.430. The continuous-mutation results therefore establish persistence of the memory effect over the specified observation window, without assuming stationarity at every setting or extrapolating to the $\mu\to0$ limit.

Together, these results extend the investment-promoting effect of trustee memory beyond mutation-free absorbing outcomes. Trustee memory attenuates a newly introduced U mutant's initial advantage, lowers its observed fixation frequency, and delays successful invasion. Under continuous mutation in both roles, longer trustee memory continues to support higher investment across the tested settings.

\section{Quantitative tests of memory-dependent propagation}
\label{sm_mechanism}

The preloaded-memory configurations in Figs.~\ref{fig:ExTrustorBad} and \ref{fig:ExTrusteeGood} of the main text illustrate possible local sequences. Here we test propagation without freezing strategies or preloading payoff histories, using memory lengths within the main parameter range. We use the ordinary synchronous rule, $L=600$, $r=0.36$, $w=10$, and 10 independent runs per point.

\begin{figure}[!htbp]
\centering
\includegraphics[width=.97\textwidth,height=0.58\textheight,keepaspectratio]{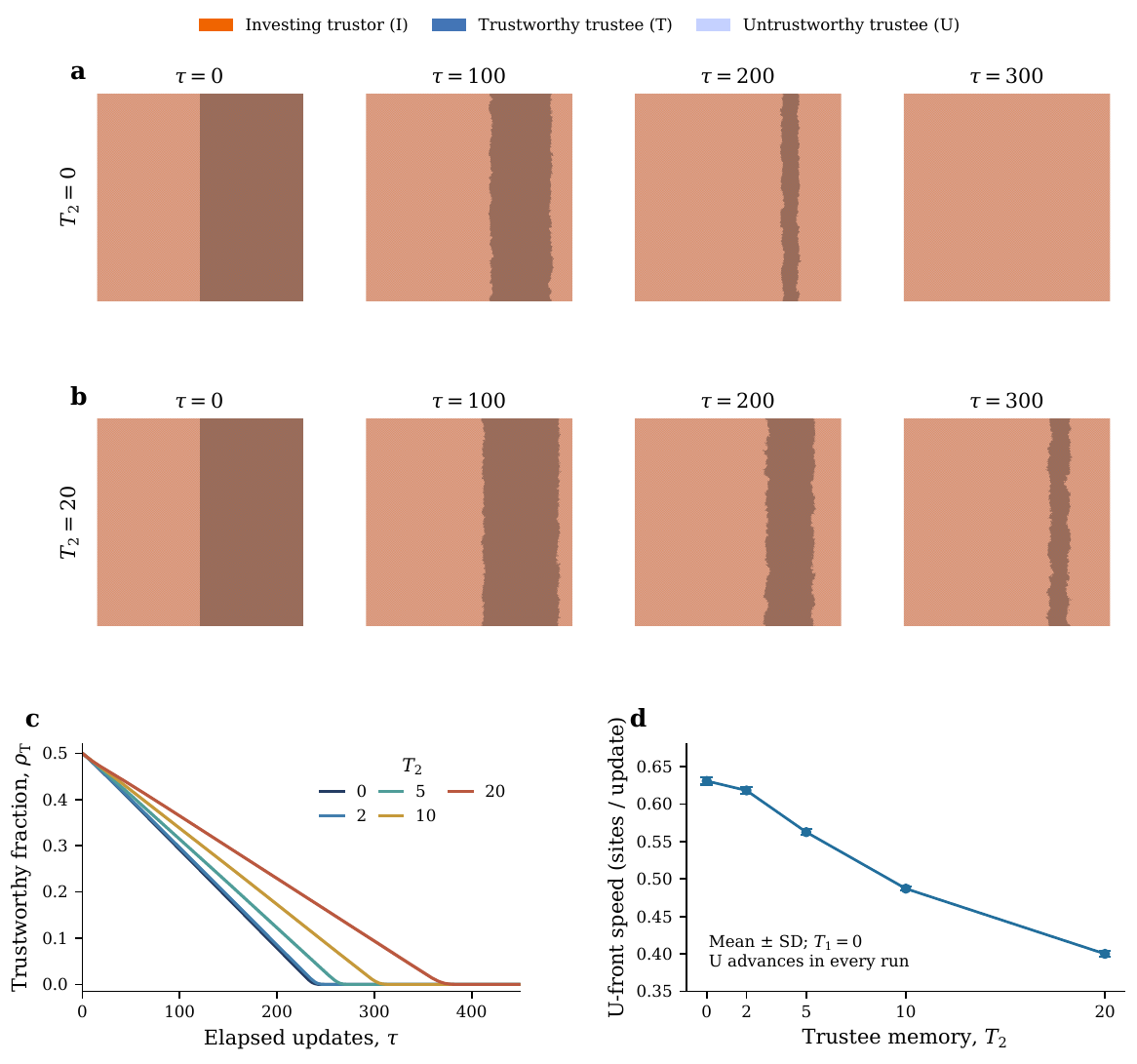}
\caption{\textbf{Trustee memory slows, but does not stop, invasion by U
in an all-I population.}
(a,b) Spatial snapshots of the first recorded replicate for $T_1=0$
and $T_2=0$ or 20, at the indicated numbers of updates after initialization.
Orange denotes I trustors; blue and light blue denote T and U trustees,
using the same strategy colors as Fig.~\ref{fig:sm_q3_initialization}. The PDF retains every site
of the $600\times600$ lattice without spatial color averaging.
The exact lattice states were reconstructed by replaying the original
seeds with added snapshot recording; both fraction trajectories match
the stored records exactly through the displayed times.
(c) Trustee fraction for five memory lengths at $T_1=0$; lines show
means and shading the minimum--maximum range over 10 independent runs.
(d) U-front speed, with error bars showing one sample standard deviation
across 10 runs. The trustor fraction remains exactly one throughout.
All panels use $L=600$, $r=0.36$, and $w=10$. This finite-domain
competition experiment does not test single-mutant invasion.}
\label{fig:sm_q3_interface}
\end{figure}

The initial lattice consists of two equal half-domains. We examine I\&T$\mid$N\&T, I\&U$\mid$I\&T, and I\&T$\mid$N\&U, for every combination of $T_1\in\{0,1,2,4,8\}$ and $T_2\in\{0,2,5,10,20\}$ (750 runs in total). Each record contains 2000 configurations, with the initial state at $t=1$ and elapsed updates $\tau=t-1$. Histories start empty and accumulate naturally; no early stopping is applied. These finite-domain competition tests follow the spatial subsystem-competition rationale of Ref.~\cite{szolnoki2011phase}, without a frozen-strategy or pre-equilibration interval. The complementary single-mutant challenge is reported separately in Sec.~\ref{sec:sm_q3_invasion}.

\begin{figure}[htbp]
\centering
\includegraphics[width=\textwidth]{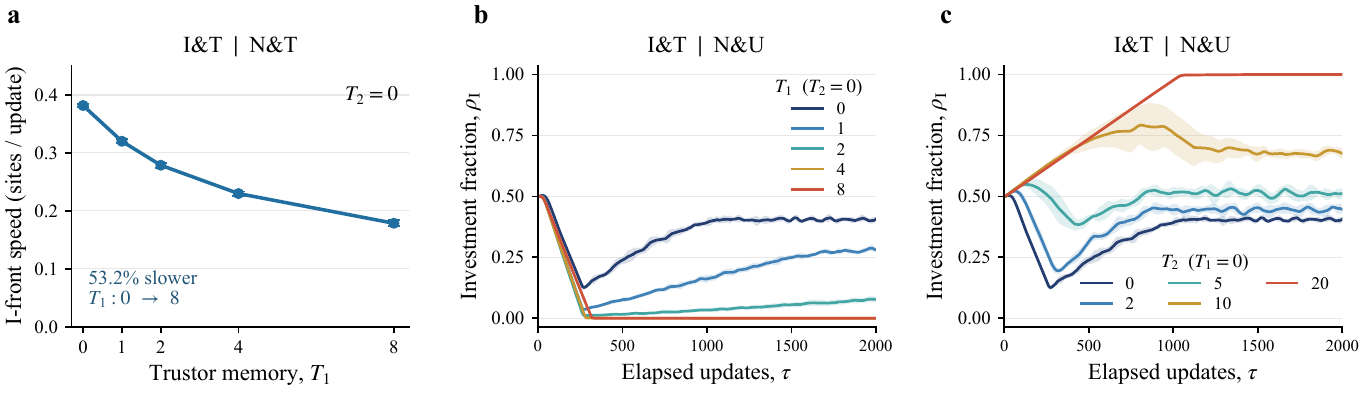}
\caption{\textbf{Propagation with naturally accumulated payoff memory.}
(a) I-front speed for I\&T$\mid$N\&T at $T_2=0$; points and error
bars give the mean and one sample standard deviation across 10 runs.
Lines connect the sampled memory lengths.
(b,c) Investment trajectories from I\&T$\mid$N\&U, varying $T_1$
at $T_2=0$ and $T_2$ at $T_1=0$, respectively. Lines and shading show
the mean and one sample standard deviation across 10 runs, with no
temporal smoothing. All panels use $L=600$, $r=0.36$, $w=10$, initially
empty histories, and no frozen-strategy interval. The complementary
U-front measurement is in Fig.~\ref{fig:sm_q3_interface}.}
\label{fig:sm_q4_mechanism}
\end{figure}

For I\&T$\mid$N\&T, all trustees remain T because U is absent. We define the area-based effective investment width $W_{\mathrm I}(\tau)=L\rho_{\mathrm I}(\tau)$ and estimate $v_{\mathrm I}=\tfrac12\,\mathrm dW_{\mathrm I}/\mathrm d\tau$. The factor $1/2$ accounts for the two interfaces under periodic boundaries. For each run, a straight line is fitted to the first half of the recorded times satisfying $0.05L<W_{\mathrm I}<0.95L$, retaining at least 20 points. At $T_2=0$, the speed decreases from $0.3817\pm0.0031$ for $T_1=0$ to $0.1785\pm0.0052$ for $T_1=8$, a reduction of 53.2\% [Fig.~\ref{fig:sm_q4_mechanism}(a)]. Uncertainties are sample standard deviations across runs. The mean within-run $R^2$ exceeds 0.998 at each of these five memory settings. As a window check, fitting all nonsaturated times with $\tau\geq3[\max(T_1,T_2)+1]$ gives endpoint speeds 0.3902 and 0.1865, preserving the slowdown.

The complementary I\&U$\mid$I\&T experiment measures the spread of an established U domain. All trustors initially use I, while trustees use U in the left half and T in the right half of the periodic lattice. Since N is absent, $\rho_{\mathrm I}=1$ throughout and $T_1$ cannot affect strategy dynamics; Fig.~\ref{fig:sm_q3_interface} therefore displays $T_1=0$. The area-based effective U-domain width and front speed are
\begin{equation}
W_{\mathrm U}(\tau)=L[1-\rho_{\mathrm T}(\tau)],\qquad
v_{\mathrm U}=\frac{1}{2}\frac{\mathrm dW_{\mathrm U}}{\mathrm d\tau}.
\end{equation}
The factor $1/2$ again accounts for the two periodic interfaces. For each run, we fit a straight line to the first half of the times satisfying $0.05L<W_{\mathrm U}<0.95L$, retaining at least 20 points.

At $T_2=0,2,5,10,20$, the speeds are $0.6307\pm0.0048$, $0.6180\pm0.0043$, $0.5625\pm0.0040$, $0.4871\pm0.0028$, and $0.4001\pm0.0038$ lattice spacings per update [Fig.~\ref{fig:sm_q3_interface}(d)], where $\pm$ denotes the sample standard deviation across 10 runs. The endpoint reduction is 36.6\%, although U fixes in all 250 runs across the tested memory pairs. Fitting all nonsaturated points with $\tau\geq3[\max(T_1,T_2)+1]$ also gives positive speeds in every run, with respective $T_1=0$ means 0.6370, 0.6282, 0.5730, 0.4958, and 0.4062. This experiment establishes slower propagation of an established U domain; the single-mutant tests in Sec.~\ref{sec:sm_q3_invasion} additionally measure invasion success.

The homogeneous role provides a structural null control in each experiment. $T_2$ cannot affect strategy dynamics in I\&T$\mid$N\&T, and $T_1$ cannot affect it in I\&U$\mid$I\&T. Independent-run endpoint estimates differ by only 0.8\% and 0.2\%, respectively (Table~\ref{tab:sm_q4_controls}). These controls isolate the measured I and U propagation channels. Neither measures an individual investor's response time following exploitation.

\begin{table}[htbp]
\centering
\caption{\textbf{Structural null controls for the isolated interfaces.}
The varied memory belongs to the homogeneous role and cannot affect
strategy evolution in that configuration. Values are front speeds
(lattice spacings per synchronous update), mean $\pm$ sample standard
deviation from 10 independent runs at each endpoint.}
\label{tab:sm_q4_controls}
\begin{ruledtabular}
\begin{tabular}{lccc}
Initial domains & Memory varied & Initial speed & Final speed \\
\hline
I\&T$\mid$N\&T & $T_2:0\to20$, $T_1=0$
 & $0.3817\pm0.0031$ & $0.3848\pm0.0047$ \\
I\&U$\mid$I\&T & $T_1:0\to8$, $T_2=0$
 & $0.6307\pm0.0048$ & $0.6319\pm0.0032$ \\
\end{tabular}
\end{ruledtabular}
\end{table}

In I\&T$\mid$N\&U, both roles can change and the two role-specific domains need not remain aligned. Consequently, $L\rho_{\mathrm I}$ need not measure the width of an intact I\&T domain. Figure~\ref{fig:sm_q4_mechanism}(b)--(c) therefore reports the investment trajectories directly. At $T_2=0$, increasing $T_1$ lowers investment over the observed window. At $T_1=0$, increasing $T_2$ raises its later level, with full investment reached for $T_2=20$ in these runs. Several trajectories contract and then recover or approach a plateau; they are not uniformly translating fronts. For example, at $(0,0)$ the mean $R^2$ of the first-half width fit is only 0.016. At $(1,0)$, the mean fitted slope changes sign when the alternative window above is used. We therefore assign neither a constant propagation speed nor a zero-speed boundary to this coupled scan.

We also record all four strategy-change counts in ordinary simulations with the structured preparation of Sec.~\ref{sec:sm_q3_initialization}, empty initial histories, and no early stopping. Each of the 35 pairs $T_1\in\{0,1,2,3,4,6,8\}$, $T_2\in\{0,2,5,10,20\}$ has 10 runs of 20000 recorded configurations. If $C_{A\to B}(t)$ counts actual changes from configuration $t-1$ to $t$, and $N_A(t-1)$ is the number of eligible source players before that update, the per-run rate is
\begin{equation}
q_{A\to B}=\frac{\displaystyle\sum_{t=10001}^{20000}C_{A\to B}(t)}
{\displaystyle\sum_{t=10001}^{20000}N_A(t-1)}.
\label{eq:sm_q4_rate}
\end{equation}
This is a source-exposure-weighted rate per update, not an unweighted average of per-round fractions or a copying probability conditioned on selecting a particular target. A zero denominator makes the rate undefined; such runs are excluded only from that rate's summary. We report finite-window measurements, without assuming stationarity at every memory pair.

Table~\ref{tab:sm_q4_rates} gives all four rates along the two single-role memory cross-sections. At $T_2=0$, $q_{\mathrm N\to\mathrm I}$ falls from 0.05104 to 0.00591 as $T_1$ increases from 0 to 3 (88.4\%). At $T_1=0$, $q_{\mathrm T\to\mathrm U}$ falls from 0.06695 to 0.02942 as $T_2$ increases from 0 to 10 (56.1\%). In contrast, $q_{\mathrm I\to\mathrm N}$ rises from 0.07502 to 0.14120 along the first cross-section. Aggregate conditional rates depend on the distribution of neighborhoods, available imitation targets, and payoff histories among the source players. They therefore do not establish a delay of individual protective I-to-N responses. The present records do not condition those responses on matched local environments, so we do not attribute the increase to a demonstrated enrichment of U around surviving investors. The isolated front measurements are the direct evidence for the two measured propagation effects; the aggregate rates describe their accompanying population dynamics.

\begin{table}[htbp]
\centering
\caption{\textbf{Conditional transition rates over $t=10001,\ldots,20000$.}
Values are means $\pm$ sample standard deviations across 10 runs unless
the number of eligible runs is given in parentheses. A dash denotes
an absent source strategy in every run; a single eligible run has no
sample standard deviation. At $(0,20)$, nine runs are all I\&T and one
is all I\&U throughout this window, so the zero rates reflect absorbing
configurations. Trustee switching after investment disappears reflects
neutral drift. Parameters are $L=600$, $r=0.36$, and $w=10$.}
\label{tab:sm_q4_rates}
\small
\setlength{\tabcolsep}{4pt}
\begin{ruledtabular}
\begin{tabular}{ccrrrr}
$T_1$ & $T_2$ & $q_{\mathrm N\to\mathrm I}$ & $q_{\mathrm I\to\mathrm N}$
 & $q_{\mathrm T\to\mathrm U}$ & $q_{\mathrm U\to\mathrm T}$ \\
\hline
0 & 0 & $0.05104\pm0.00011$ & $0.07502\pm0.00018$ & $0.06695\pm0.00007$ & $0.10133\pm0.00026$ \\
1 & 0 & $0.04029\pm0.00009$ & $0.10547\pm0.00010$ & $0.08748\pm0.00009$ & $0.10974\pm0.00021$ \\
2 & 0 & $0.02627\pm0.00013$ & $0.12603\pm0.00012$ & $0.10552\pm0.00022$ & $0.10789\pm0.00026$ \\
3 & 0 & $0.00591\pm0.00153$ & $0.14120\pm0.00045$ & $0.13364\pm0.00278$ & $0.06894\pm0.00967$ \\
4 & 0 & $0.00000\pm0.00000$ & --- & $0.12799\pm0.01251$ & $0.02968\pm0.00748$ \\
6 & 0 & $0.00000\pm0.00000$ & --- & $0.12537\pm0.01496$ & $0.03036\pm0.00754$ \\
8 & 0 & $0.00000\pm0.00000$ & --- & $0.12730\pm0.01745$ & $0.03182\pm0.01083$ \\
\hline
0 & 2 & $0.04280\pm0.00015$ & $0.05363\pm0.00013$ & $0.05317\pm0.00006$ & $0.07292\pm0.00023$ \\
0 & 5 & $0.04403\pm0.00010$ & $0.04171\pm0.00016$ & $0.04347\pm0.00014$ & $0.07518\pm0.00020$ \\
0 & 10 & $0.05939\pm0.00022$ & $0.02862\pm0.00015$ & $0.02942\pm0.00016$ & $0.10218\pm0.00053$ \\
0 & 20 & --- & $0.00000\pm0.00000$ & $0.00000\pm0.00000\ (9)$ & $0\ (1)$ \\
\end{tabular}
\end{ruledtabular}
\end{table}

\section{Joint memory dependence across return ratios and selection intensities}
\label{sm_joint_parameters}

We examine how the return ratio and selection intensity affect the opposing memory effects observed in the main-text baseline cross-sections at $r=0.36$ and $w=10$. The aim is to assess where these directions recur and where they depart from the baseline pattern. We test all 25 combinations of $r\in\{0.34,0.36,0.40,0.42,0.46\}$ and $w\in\{2.5,5,10,20,40\}$. At $L=300$, every integer pair $T_1,T_2=0,1,\ldots,30$ contributes three independent runs, giving 72075 runs for the heatmaps. All runs use synchronous updating, the structured preparation of Sec.~\ref{sec:sm_q3_initialization}, and initially empty payoff histories.

\begin{figure}[!htbp]
\centering
\includegraphics[width=0.95\textwidth]{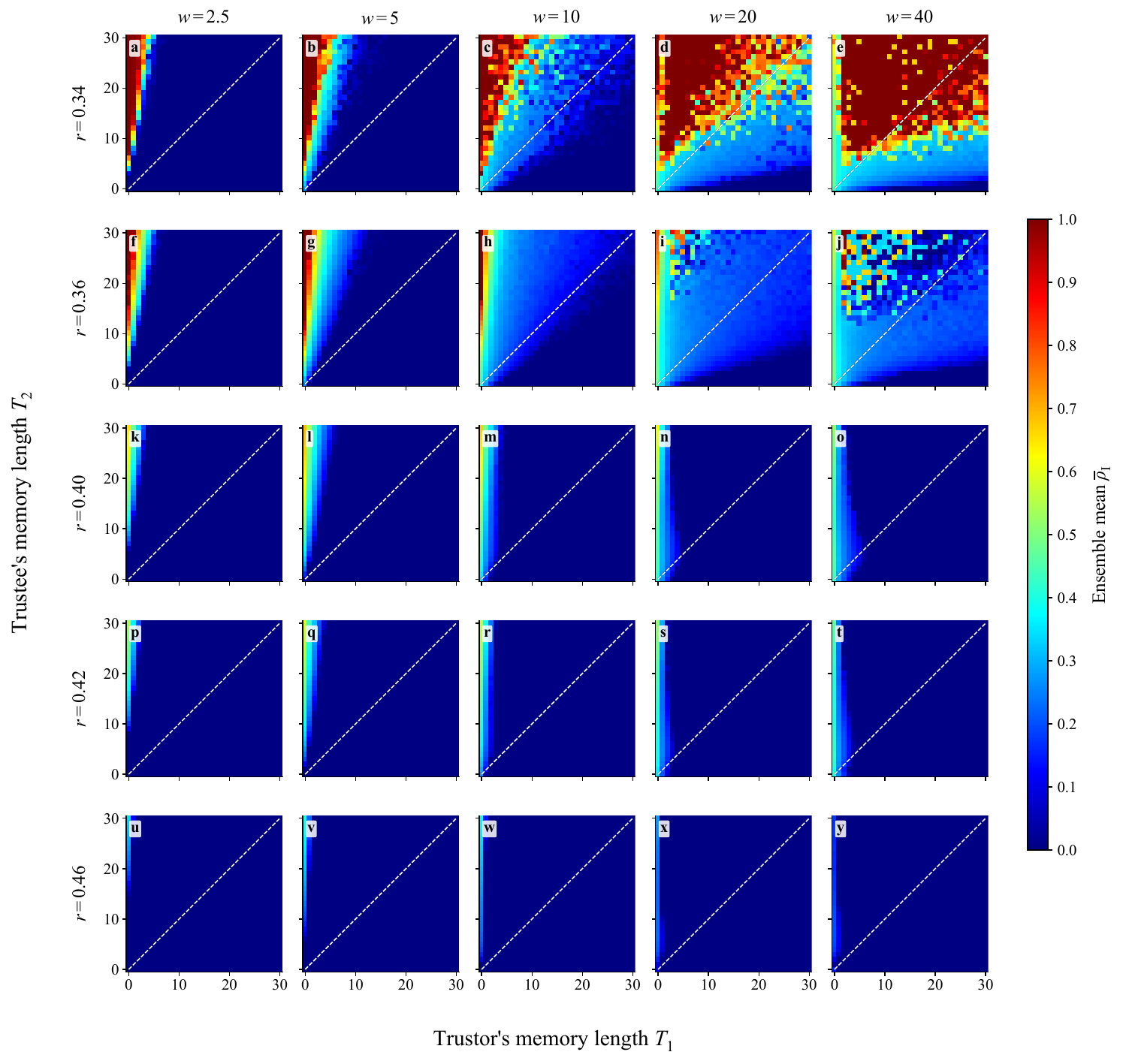}
\caption{\textbf{Parameter dependence of investment across the joint memory plane.}
Rows vary $r$ and columns vary $w$. Each cell shows the arithmetic mean of three independent run averages of $\rho_{\mathrm I}$ over rounds 5001--10000 at $L=300$. Every integer pair $(T_1,T_2)\in[0,30]\times[0,30]$ is measured, using the same structured preparation and initially empty histories. All panels share the color scale from 0 to 1 used in Fig.~\ref{fig:TrustorBad}(e,f) of the main text; no interpolation is applied. Dashed lines mark $T_1=T_2$. The maps include absorbing outcomes and unresolved transients and represent finite-window investment levels.}
\label{fig:sm_q5_investment}
\end{figure}

\begin{figure}[!htbp]
\centering
\includegraphics[width=0.95\textwidth]{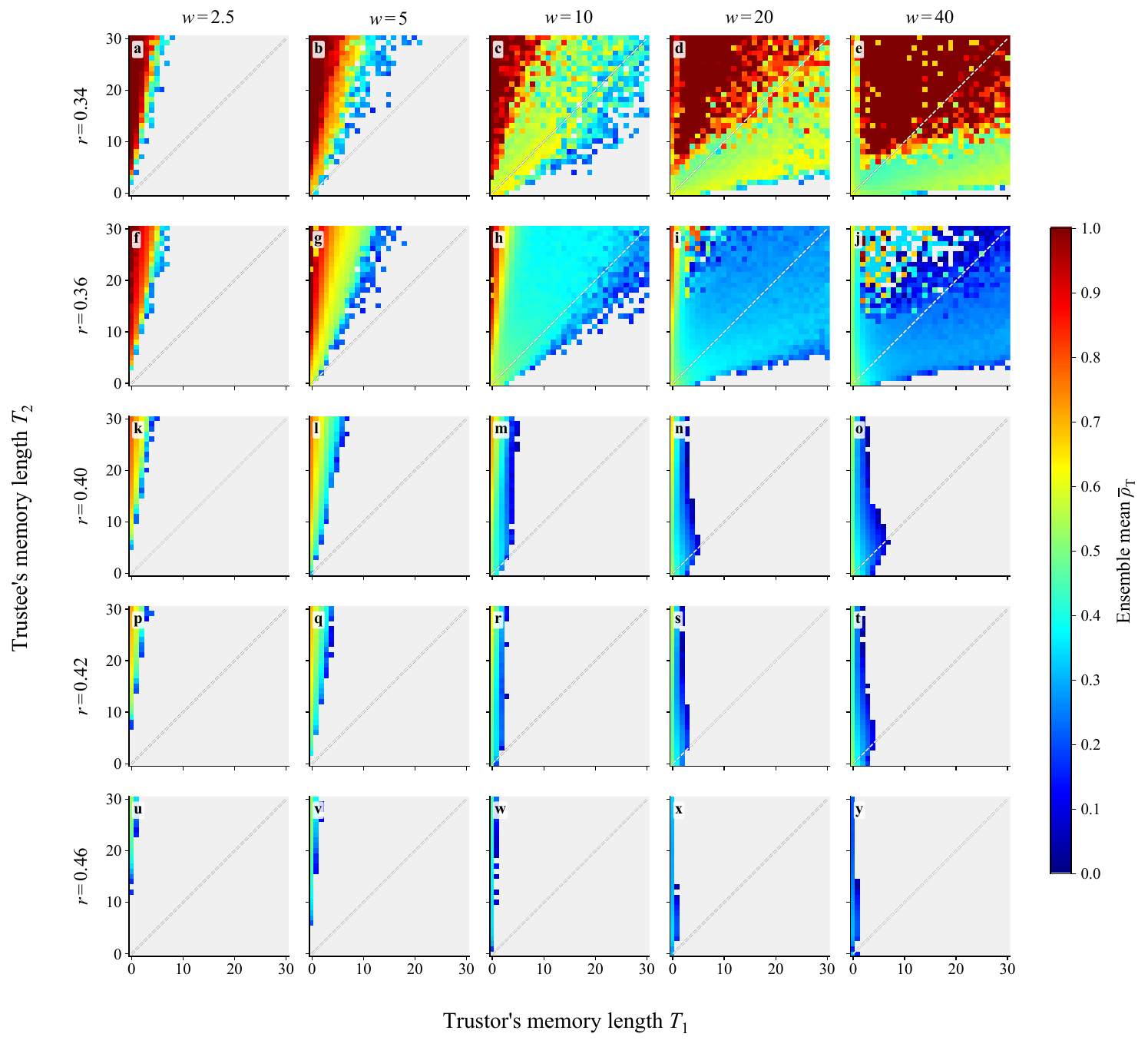}
\caption{\textbf{Trustworthy fractions corresponding to the joint investment maps.}
The parameters, initial preparation, runs, measurement window, and panel arrangement are the same as in Fig.~\ref{fig:sm_q5_investment}. Color shows the arithmetic mean of the three run averages of $\rho_{\mathrm T}$, on the same 0--1 scale. Gray masks cells with no investment throughout the averaging window in all three runs. Elsewhere, all three runs contribute to the mean, including investment-free or absorbing realizations. Dashed lines mark $T_1=T_2$. The maps allow the effects of changing either memory length to be assessed at fixed values of the remaining parameters.}
\label{fig:sm_q5_trustworthiness}
\end{figure}

Each run contains 10000 recorded configurations, including the initial state at $t=1$, and the role-specific fractions are averaged over rounds 5001--10000. Fixation of one role does not stop a run; after both roles become homogeneous, their fractions remain constant and are retained through the measurement window. Each cell in Figs.~\ref{fig:sm_q5_investment} and \ref{fig:sm_q5_trustworthiness} shows the arithmetic mean of the first three independent run averages, including at points with additional replicates. Every integer memory pair is measured directly, without interpolation. To assess the effect of either memory length, we compare cells while holding the other memory length, $r$, and $w$ fixed.

The investment maps show a recurring concentration of higher investment at shorter trustor memory and longer trustee memory, with substantial changes in its extent across $r$ and $w$ [Fig.~\ref{fig:sm_q5_investment}]. At $r=0.34$ and $0.36$, increasing $w$ from 10 to 40 enlarges the region with mean investment above 0.3 [panels (c)--(e),(h)--(j)]. Here 0.3 is the descriptive criterion used in Fig.~\ref{fig:RegimeT1T2} of the main text. At $r=0.40$ and $0.42$, appreciable investment is largely confined to short trustor memory, and stronger selection does not uniformly expand this region [panels (k)--(t)]. The diagonal $T_1=T_2$ provides a visual reference, but the position of a high-investment region relative to it does not establish the separate effects of changing $T_1$ or $T_2$.

Direct comparisons reveal departures from the baseline directions. At $r=0.34$, $w=40$, and $T_2=20$, increasing $T_1$ from 0 to 2 raises the displayed mean investment from approximately 0.537 to 1 and the mean trustworthy fraction from 0.618 to 1. Thus, longer trustor memory need not suppress either observable. Conversely, at $r=0.46$, $w=40$, and $T_1=0$, increasing $T_2$ from 10 to 20 lowers mean investment from approximately 0.200 to 0.160 and mean trustworthiness from 0.274 to 0.207. Longer trustee memory therefore need not improve either observable throughout the joint parameter space. These comparisons describe the plotted three-run means over the specified observation window.

The return-ratio value $r=4/9$ requires a separate interpretation. Our baseline lies in the interval $1/3<r<4/9$ discussed for ordinary investment in the earlier lattice study~\cite{Zha26}. In the local configuration with three trustworthy and one untrustworthy trustee neighbors, an investing trustor receives the instantaneous average payoff $\pi_{\mathrm I}=9r/4$, whereas a noninvestor receives $\pi_{\mathrm N}=1$. The condition $r<4/9$ therefore makes noninvestment more profitable in this configuration. This local payoff comparison motivates the baseline regime, but does not by itself determine the direction of memory effects when imitation depends on accumulated payoff histories.

Indeed, the baseline directions can occur locally above $4/9$. At $r=0.46$, $w=5$, and $T_1=0$, increasing $T_2$ from 10 to 30 raises the displayed mean investment and trustworthy fractions from approximately $(0.180,0.358)$ to $(0.399,0.523)$ [Figs.~\ref{fig:sm_q5_investment}(v) and \ref{fig:sm_q5_trustworthiness}(v)]. At the same $r$ and $w$, fixing $T_2=30$ and increasing $T_1$ from 0 to 1 lowers these means to $(0.227,0.378)$. Thus, $r<4/9$ is not a necessary condition for observing these directions locally in the present simulations. The strong-selection example at $r=0.34$ also shows that this inequality does not guarantee both directions throughout the memory plane.

Investment and trustworthiness must be interpreted together. Under mutation-free imitation, investment can remain fixed after U replaces T because an absent N strategy cannot reappear. Figure~\ref{fig:sm_q5_trustworthiness} therefore reports the trustworthy fractions from exactly the same runs as the investment map. Gray cells indicate zero investment throughout the averaging window in all three runs; they do not denote a zero trustworthy fraction. All other cells include all three runs, even when their terminal outcomes differ.

The joint scans establish that the direction and magnitude of memory effects depend on the return ratio, selection intensity, and the other role's memory. The opposing effects reported in the main-text baseline cross-sections recur in parts of this larger parameter space, but are not universal monotonic relations. The five sampled selection intensities do not identify a common interval of $w$ over which both directions hold throughout the memory plane. These results concern the stated finite size, initial preparation, and observation window; three runs per cell do not establish precise extinction probabilities or stationary phase boundaries.

\end{document}